\documentclass[twocolumn,floatfix,showpacs,notitlepage,superscriptaddress,pre,aps]{revtex4-2}
\usepackage{verbatim}
\usepackage{graphicx}
\usepackage{dcolumn}
\usepackage{bm}% b
\usepackage{graphicx}
\usepackage{dcolumn}
\usepackage{amsmath}
\usepackage{amssymb}
\usepackage{color}
\usepackage{mathtools}
\usepackage{url}
\usepackage{caption}
\usepackage{caption}
\usepackage{ragged2e}
   \DeclareCaptionJustification{myjustified}{\justifying}
\usepackage[nodisplayskipstretch]{setspace}
\usepackage[colorlinks=true, allcolors=blue]{hyperref}
\usepackage{tabularray}
\begin{document}

\title{Bacterial retention in the small intestine: A numerical study of the interplay of fluid flow, nutrient availability, and surface geometry}

\author{Bibhas Kumar}
 \affiliation{Department of Mechanical Engineering, Iowa State University, Ames, Iowa 50011}
 
\author{Saikat Mukherjee}%
\email{Corresponding author: saikatm@iastate.edu}
\affiliation{Department of Mechanical Engineering, Iowa State University, Ames, Iowa 50011}
 \email{saikatm@iastate.edu}

\begin{abstract}
    The microbiota residing in the small intestine (SI) plays a crucial role in digestion and overall health. Bacterial growth and retention in the SI are modulated by the interplay between advection, diffusion, nutrient absorption, reaction with available nutrients, and geometry. We numerically investigate a coupled reaction-advection-diffusion model of bacteria and nutrients in an idealized SI segment, and introduce a timescale framework to identify dominant transport regimes. Over physiologically relevant timescales, we find that fluid flow simultaneously promotes bacterial washout and nutrient availability for bacterial growth, leading to optimal Damk\"ohler numbers, $\mathrm{Da}_B \sim \mathcal{O}(1)$, that maximize bacterial retention. By resolving the crypts and villi at the luminal surface, we find that they further enhance this retention by providing a near-wall diffusion-dominated niche. We define a nutrient-bacteria coupling ratio $\kappa$, which quantifies the relative strength of nutrient depletion to bacterial growth. Bacterial retention scales inversely with $\kappa$, overall, with small values $\kappa \ll 1$ yielding large bacterial concentrations, except in flow-dominated regimes $\mathrm{Da}_B \ll 1$, where it becomes insensitive to decreasing $\kappa$ beyond a threshold due to washout and absorption-limited nutrient availability. We also find that nutrient absorption kinetics plays a key role in regulating bacterial retention, with nutrient-dependent absorption enhancing bacterial growth in flow-dominated regimes. Finally, we explore the effect of intestinal geometry through a shape factor $\chi$, characterizing crypt spacing, and find that bacterial retention is maximized at intermediate values of $\chi$. Overall, we find that when flow is fast relative to bacterial growth, the combined effects of crypt geometry, nutrient-dependent absorption, and small values of $\kappa$ enhance bacterial retention and protect against washout. 
\end{abstract}

\maketitle

\begin{center}
\small
Accepted for publication in \textit{Physical Review E} on December 4, 2026.

\end{center}

\section{Introduction}
The intestine harbors a complex microbiota from birth, which has coevolved with the host~\cite{donaldson2016gut,moeller2016cospeciation}, and plays a key role in digestion and overall health~\cite{willyard2021gutBRAIN,  motta2021gastrointestinal,hung2024autism, travagli2020parkinson}. An adult human gastrointestinal tract consists of a high concentration of bacterial species whose density increases along its length: duodenum, jejunum, ileum, and colon, respectively, contain approximately $10^{2},\ 10^{4},\ 10^{7},\ \text{and}\ 10^{11}\ \mathrm{cells/mL}$~\cite{hayashi2005molecular,kastl2020structure} of bacteria. The bacterial communities consist of gram-positive, gram-negative, facultative anaerobic, strict anaerobic, and more, which adapt to factors like age, diet, and other types of fluctuations~\cite{donaldson2016gut, hayashi2005molecular,martinez2018small_diet_mice,schlomann2019timescales}. This diverse microbial flora in the intestine complements host physiology by synthesizing nutrients, essential vitamins, and drugs, by producing specialized metabolites for the host~\cite{koppel2017chemical_xenobiotics,sharon2014specialized,koh2016dietary}, and by enhancing colonization resistance against pathogens~\cite{caballero2023microbiota}. Disruptions in intestinal bacterial concentrations are associated with fluctuations induced by dietary change~\cite{schlomann2019timescales}, pathological conditions like small intestinal bacterial overgrowth~\cite{saffouri2019small}, exocrine pancreatic insufficiency~\cite{frost2019impaired}, gastroparesis~\cite{camilleri2018gastroparesis_kappa}, and short bowel syndrome~\cite{cleminson2025gut}.

Due to their crucial role in human health, it is important to understand how bacterial dynamics are engineered by the complex flow and transport environments in the intestinal tract. Fluid flow, in general, promotes washout of bacterial species in the small intestine (SI). However, simultaneously, fluid flow also facilitates nutrient availability for bacterial growth by transporting nutrients from the stomach to the SI and along the intestine~\cite{codutti2022changing,cremer2016effect}. Fluid flow in the SI is driven by the deformation of the smooth muscle cells that line the SI lumen, induced by peristalsis, segmentation~\cite{codutti2022changing, ailiani2009quantitative_brassure,ishikawa2011transport},  migrating motor complexes~\cite{dalenback1998human_MMC}, and high-amplitude propagating contractions~\cite{milkova2020nature_HAPS}. Although the frequency and wavelength of these deformations have typically been found to have a limited effect, the bulk flow induced by these deformations influences the nutrient-bacterial dynamics and has been the subject of multiple investigations~\cite{codutti2022changing,ishikawa2011transport,cremer2016effect,wang2010multiscale}. 

To add to the complexity, the inner surface of the SI contains finger-like projections known as villi, which improve nutrient absorption by increasing the effective surface area~\cite{kai2021intestinal, helander2014surfacesi}. The resulting nonuniform surface geometry can dynamically modulate the hydraulic resistance to the bulk flow. The gaps between the villi, called crypts, have been hypothesized to promote bacterial retention and quorum sensing~\cite{wong2023fluid,kim2016quorum}. From a fluid mechanics standpoint, the region beneath the villi is diffusion-dominated and lies within the boundary layer of the bulk flow, providing a niche that can favor bacterial survival~\cite{kim2016quorum,wong2023fluid} against washout by the bulk flow~\cite{cremer2016effect}. Moreover, the nonuniform luminal surface absorbs nutrients from the bulk and modulates the available nutrients for bacterial growth and retention in the SI. The crypts are also coated by a layer of mucosa, which is thought to facilitate bacterial retention~\cite{johansson2013gastrointestinal_mucus,gustafsson2012ex_mucus,ermund2013studies_mucoasal}. Pathological conditions, including Crohn's disease~\cite{torres2017crohn}, celiac disease~\cite{caio2019celiac}, tropical sprue~\cite{brown2014tropical}, and enteropathy~\cite{gentile2012autoimmune} are known to affect the crypt spacing and morphology.

Indeed, spatial variations of gut microbiota reveal the selective colonization of crypts by bacteria such as \textit{B. fragilis}~\cite{donaldson2016gut}. Microfluidic experiments similarly reveal that crypts can also promote biofilm formation and quorum sensing~\cite{wong2023fluid,kim2016quorum}. Fluid mechanics simulations at the scale of crypts suggest that the flow induced by villi-motion can induce micro-mixing that complements the macro-mixing induced by the bulk flow~\cite{wang2010multiscale,lim2015flow, wang2017three_brassure, wang2015analysis_brassure,wang2012comparison_brassure}. 

Nutrients in the SI undergo diffusion, advection due to the bulk flow, absorption by the villi, and reaction with the bacteria. Consequently, bacterial growth is strongly influenced by transport parameters and underlying surface geometry which modulate nutrient availability. The combined dynamics of bacteria and nutrients in the intestine have been the subject of numerous theoretical and experimental investigations. Ref.~\cite{jones2019steady_LVM} models the gut microbiome using a generalized Lotka–Volterra system of ordinary differential equations to capture interacting microbial populations, while Ref.~\cite{wang2020control_LVM} extends this approach to demonstrate how modifying effective interaction parameters can control transitions between microbial states. Ref.~\cite{cremer2016effect} using a mini-gut microfluidic model of the colon showed that active mixing due to contractions plays a key role in sustaining gut microbiota by inducing a chemical equilibrium with the nutrients. Ref.~\cite{codutti2022changing} quantified the combined transport dynamics in the SI with a 1D model of coupled reaction-advection-diffusion equations and found that the competition of bulk flow, effective diffusivity, and nutrient absorption strength helps in optimizing bacterial growth. Ref.~\cite{ishikawa2011transport} numerically simulated peristaltic fluid flow and transport dynamics in a compliant tubular domain and demonstrated that peristaltically driven flow generates strong radial heterogeneity in velocity, oxygen, and nutrient fields, leading to preferential bacterial growth near the intestinal wall rather than in the lumen center. This implies that resolving the wall microstructure, such as villi and crypts, may affect the transport dynamics beyond what smooth-wall models predict~\cite{winne1989effect_villosity}. Incorporating crypts and villi into numerical simulations is therefore expected to further modulate the coupled dynamics of nutrient–bacteria interactions.

Numerical models~\cite{ishikawa2011transport,codutti2022changing} of the coupled nutrient-bacterial dynamics are crucial because it is difficult to quantify \textit{in vivo} bacterial dynamics in the SI due to limitations in imaging~\cite{kolesnikov2015intravital_2PHOTON, jang2018two_2_PHOTON, donaldson2016gut, cremer2016effect}. Thus, numerical simulations, together with \textit{in vitro} experiments~\cite{cremer2016effect,wong2023fluid,kim2016quorum}, can provide mechanistic insights into this rich and multiscale system. Additionally, numerical simulations allow explorations of parameter regimes that are not always accessible experimentally. A central challenge in computationally modeling nutrient–bacteria dynamics in the small intestine, however, is resolving the wide separation of length scales. The villi and crypts occupy only a small fraction of the intestinal radius (typically $10$\% percent)~\cite{kiela2016physiologyvilli}, whereas the tortuous length of the small intestine spans orders of magnitude larger ($200-300$ times~\cite{wilson2017novel}), leading to a large geometric aspect ratio. 

Motivated by the above challenges, we numerically investigate a combined model of bacteria and nutrients in a representative segment of the SI. We solve the reaction–advection–diffusion equations for bacteria and nutrients in an axisymmetric domain lined with villi, enabling us to examine the combined effects of advection, diffusion, reaction, absorption by the luminal surface, and luminal geometric variations. A central goal of this work is to elucidate how fluid flow, nutrient availability in the bulk, and crypt spacing jointly influence bacterial growth and retention.

The paper is organized as follows. In Sec.~\ref{sec:approach} we describe the computational domain, introduce the governing equations, elaborate our numerical approach, discuss the boundary and initial conditions, and describe the nondimensional parameters and timescales of the problem. In Sec.~\ref{sec:results}, we present our main findings. We begin with a comparison of the different timescales that are relevant for the problem, which forms the basis of our analysis of the rest of the subsequent results. We then study the effect of fluid flow on nutrient and bacterial dynamics in the SI. We then explore the variation in the nutrient-bacteria coupling ratio, which compares the nutrient depletion rate with the bacterial growth rate. We then discuss the role of nutrient-absorption kinetics on bacterial growth and retention. We further examine the effect of crypt spacing on bacterial retention. Lastly, we discuss our results and present our concluding remarks in Sec.~\ref{sec:conclusions}. 

\section{Approach} \label{sec:approach}

\subsection{Computational domain}
\begin{figure}[h!]
    \centering    
    \includegraphics[width=1.0\linewidth]{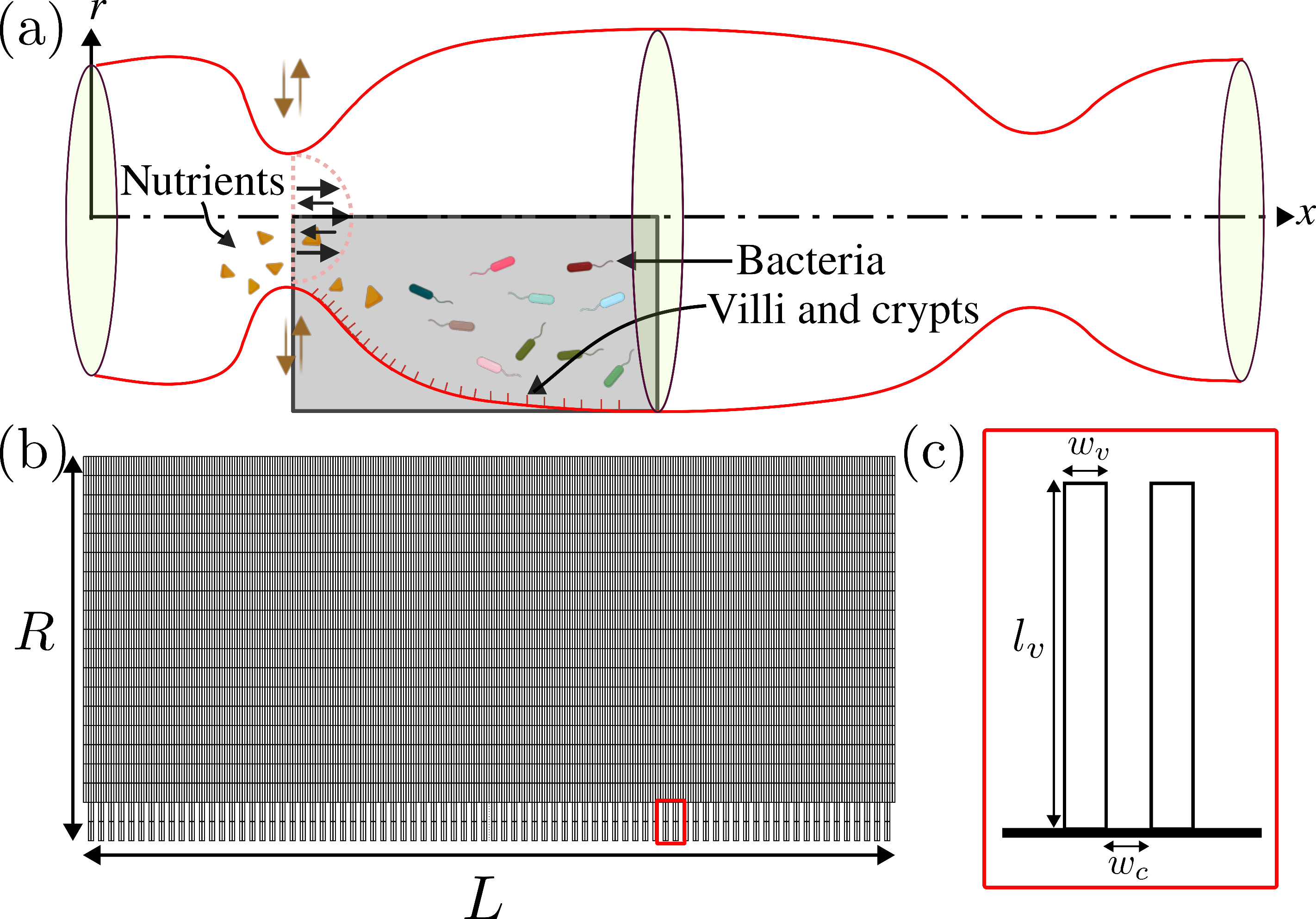}
    \caption{The computational domain. (a) Schematic showing an idealized segment of the small intestine, with a pair of contractions induced by the wall motility. The fluid flow and the contractions at the left pinch-off are shown by arrows. The axisymmetric control volume of interest is shown by the gray rectangular region, showing bacteria, incoming nutrients in the left boundary, and crypts and villi on the bottom. The schematic is not drawn to scale. (b) Computational mesh of the axisymmetric domain of interest with radius $R$, length $L$, and with villi on the bottom wall. (c) The dimension of a pair of villi is magnified and shown on the right, where $l_v$ is the height of a villus, $w_v$ is the width, and $w_c$ is the width of the space between two villi, called a crypt.}
    \label{fig:fig1}
\end{figure}

Figure~\ref{fig:fig1} shows the computational domain used for the study. A schematic of a segment of the SI is shown in Fig.~\ref{fig:fig1}(a). The arrows indicate the contractions and the flow profile induced by the contractions. The gray shaded region in Fig.~\ref{fig:fig1}(a) is the axisymmetric control volume (CV) under investigation. The nutrients at the inlet of the CV and the bacteria inside the CV are shown. The villi (finger-like projections) and crypts (spacings between the villi) are indicated at the bottom boundary.

The axial extent of the CV is equal to twice the radius of the domain with an added villus, $L\!=\!2R+w_v$, where $R$ is the radius of the SI, resulting in an aspect ratio of $\Gamma \!=\! L/R \!=\! 2+\frac{w_v}{R}$. The choice of the CV is motivated by a symmetry argument of peristaltic fluid flow. The typical wavelengths of peristalsis in the SI is $\lambda \!=\!4R$~\cite{ishikawa2011transport,subashi2023modelAMPLITUDE,cremer2017effect} and can be divided into two zones based on a reflection-symmetry about the vertical midplane (for instance, see Fig.~4 in Ref.~\cite{ishikawa2011transport}).

We show the axisymmetric computational mesh in Fig.~\ref{fig:fig1}(b). The bottom wall of the computational domain is decorated with finger-like projections that mimic the villi. Fig.~\ref{fig:fig1}(c) shows the geometry corresponding to two villi, highlighted by a rectangle in  Fig.~\ref{fig:fig1}(b). The length and width of the villi are taken to be $l_v \!=\!0.1R$~\cite{kiela2016physiologyvilli,winne1989effect_villosity, moog1981lining, watson2014villupic} and $w_v \!=\!1.25 \times 10^{-2}R$~\cite{maj2003microvascularCRYPT, lim2015flow} respectively. 

The width of the crypt $w_c$ is variable, and we define a shape factor
\begin{equation}
    \chi = w_c/w_v
    \label{eq:chi}
\end{equation}
which we vary in the course of the study. The majority of our results are with $\chi\!=\!1$, or when the villi width and the crypt spacing are the same, which is a physiologically grounded choice~\cite{maj2003microvascularCRYPT,winne1989effect_villosity}, and has previously been adopted in numerical simulations~\cite{wang2017three_brassure, winne1989effect_villosity}, and corresponds to a total of 80 villi in the domain of interest of this study. We compare the results with $\chi=0$, or a domain where the villi are merged. We then study the effect of varying $\chi$ on the bacterial dynamics in Sec.~\ref{sec:chi-bacteria}.

\subsection{Governing equations}
We solve the conservation of mass and the momentum equations for the fluid flow in the small intestine segment in the axisymmetric formulation without swirl. Expressed in nondimensional vector form, these are,
\begin{equation}
    \vec{\nabla}\cdot\vec{u}=0,
    \label{eq:mass}
\end{equation}
\begin{equation}
\mathrm{Re} \bigg(\frac{\partial\vec{u}} {dt} +  \vec {u} \cdot \vec{\nabla}\vec u\bigg)=-\vec\nabla P + \nabla^2\vec{u}.
\label{eq:momentum}
\end{equation}
Here $\vec{u} = u_r \hat{r} + u_x \hat{x}$, where $(r,x)$ are the nondimensional cylindrical coordinates, $(\hat{r},\hat{x})$ are the unit vectors,  and $u_r(r,x,t)$ and $u_x(r,x,t)$ are the components of the velocity in each coordinate. The operators in the cylindrical coordinates follow the form $\vec{\nabla}\cdot\vec{u} \!=\! \frac{1}{r}\partial_r(ru_r) + \partial_x (u_x)$ and $\nabla^2 \vec{u} \!=\! \frac{1}{r} \partial_r (r \partial_r \vec{u}) + \partial_x^2(\vec{u}) - \frac{u_r}{r^2} \hat{r}$. The length scale used for nondimensionalization is the radius $R$. The velocity is scaled by the maximum flow speed $U$ at the inlet, yielding the advection timescale of $\tau_\text{adv}\!=\!{R}/{U}$. The Reynolds number $\mathrm{Re}\!=\!UR/\nu$ is defined as the ratio of inertial to viscous forces, where $\nu \!=\! 1 \times 10^{-6}  \mathrm{m}^2/\mathrm{s}$ is the kinematic viscosity of water. Our investigations are typically in the range $0.015 \leq \mathrm{Re} \leq 15$, meaning the viscous effects dominate the dynamics and the left-hand side of Eq.~\eqref{eq:momentum} can be neglected, yielding the Stokes equation. It is interesting to note that gastrointestinal fluid is more viscous than water~\cite{donaldson2016gut}, which would lower the Re further, keeping the flow well within a regime where viscous forces dominate inertia.

The nutrient and bacterial concentration fields, $N(r,x,t)$ and $B(r,x,t)$, are represented by two coupled scalar equations for the flow field Eqs.~\eqref{eq:mass}-\eqref{eq:momentum}. Expressed in the nondimensional vector form, these are,
\begin{equation}
    \frac{\partial N}{\partial t} + \vec {u}\cdot\vec{\nabla} N = \frac{1}{\mathrm{Pe}_N} \nabla^2N  -\mathrm{Da}_N B \frac{N}{\bar{N} + N},
    \label{eq:nutrients}
\end{equation}
\begin{equation}
    \frac{\partial B}{\partial t} + \vec {u}\cdot\vec{\nabla} B = \frac{1}{\mathrm{Pe}_B} \nabla^2B + \mathrm{Da}_B B \frac{N}{\bar{N} + N}.
   \label{eq:bacteria}
\end{equation}
  The two-species system of bacteria and nutrients is coupled with each other by a nonlinear reaction term that follows Monod kinetics~\cite{monod2012growth}, where, $\bar{N}$ is the dimensionless nutrient concentration cutoff that physically characterizes the extent to which bacterial growth is nutrient-limited. We use $\bar{N}=0.1$, which is in the range of past studies that explore transport dynamics in the gut~\cite{codutti2022changing,cremer2016effect}. The concentration fields are nondimensionalized with reference concentrations $B_0$, {the initial bacterial concentration inside the domain, and} $N_0$, {the inlet nutrient concentration,} respectively, with values provided in Table~\ref{table:tab1}. It is useful to note that $\bar{N}$ is a fixed dimensionless cutoff used in Monod kinetics, while $N_0=0.1$~M is the dimensional scale (Table~\ref{table:tab1}).

{For $N \! \!\gg \! \!\bar{N}$, the reaction terms reduce to $B {N}/({\bar{N} + N}) \!\approx\! B$ implies that bacterial growth is saturated and independent of nutrient concentration. In this regime, adding more nutrients does not lead to faster bacterial growth. For $N \!\ll\! \bar{N}$, the reaction terms reduce to $B {N}/({\bar{N} + N}) \!\approx\! BN/\bar{N}$ corresponding to a nutrient-limited regime where bacterial growth strongly depends on nutrient concentration. Reaction kinetics of this form have been implemented in previous numerical studies of bacteria and nutrients in the intestine~\cite{codutti2022changing,ishikawa2011transport,cremer2016effect}. The Damk\"ohler numbers, $\mathrm{Da}_N$ and $\mathrm{Da}_B$ represent the ratio of the advection timescale and the reaction timescales, corresponding to nutrient depletion and bacterial growth, respectively. For bacteria and nutrients, this yields, 
\begin{equation}
\begin{aligned}
\mathrm{Da}_B &= \gamma_B \frac{R}{U},
\qquad
\mathrm{Da}_N &\! \! \! \! \! \! = \! \gamma_N \frac{R B_0}{N_0 U},
\end{aligned}
\label{eq:globalDa}
\end{equation}
where $\gamma_B$ is the bacterial growth rate and $\gamma_N$ is the rate of nutrient depletion from the domain by bacteria.}
 
The P\'eclet numbers $\mathrm{Pe}_{B}$ and $\mathrm{Pe}_{N}$ represent the ratio of the diffusion timescale of bacteria and nutrients to the advection timescale across a length $R$. The flow field is expected to have a significant influence on the transport of the species compared to diffusion when $\mathrm{Pe} \! \gtrsim \! \mathcal{O}(1)$. We have assumed that the diffusivity of nutrients and bacteria is the same, $D_B \! =\! D_N \!=D=\! 2 \times 10^{-9}$ m$^2$/s. This modeling simplification in diffusivity considers the nutrients as molecules of size 1~\AA~\cite{codutti2022changing}, and the bacteria as strongly motile with comparable effective diffusivity because of run-and-tumble motion. While the passive diffusivity of bacteria is several orders of magnitude smaller, motile bacteria such as \textit{E.~coli} exhibit an effective diffusivity that can approach this value~\cite{berg2004coli}, which we take as an upper estimate, yielding, 
\begin{equation}
    \mathrm{Pe}\!=\!\mathrm{Pe}_{B}\!=\!\mathrm{Pe}_{N} \!=\! UR/D.
    \label{eq:peclet}
\end{equation}
We vary the P\'eclet number by changing the characteristic flow speed $U$, the maximum flow speed at the inlet, while keeping the diffusivities constant. Prior studies report intestinal flow speeds to fall within the range $ 0.1 \ \mu\text{m}/\text{s} \leq U \leq 10^3 \mu\text{m/s}$~\cite{codutti2022changing,cremer2016effect,ishikawa2011transport,wong2023fluid}, which we adopt in this study (Table~\ref{table:tab1}). With $D = 2\times10^{-9}\,\text{m}^2/\text{s}$ and $R = 1.5\times10^{-2}\,\text{m}$, this yields a range of P\'eclet numbers $0.75 \leq \mathrm{Pe} \leq 7500$.

\subsection{Numerical approach}
We next discuss the boundary and initial conditions, starting with the boundary and initial conditions of the flow field. We impose a Dirichlet boundary condition for the flow field at the inlet $x\!=\!0$, corresponding to Eq.~\eqref{eq:womersley}, and an outflow boundary condition with $P\!=\!0$ at the outlet of the domain, $x\!=\!L$. The bottom luminal wall is a no-slip boundary for the fluid with $\vec{u}|_{S}\!=\!\vec{0}$, where we use $S$ to describe the luminal surface with crypts and villi. An axisymmetric boundary condition is imposed on the top wall, $r\!=\!0$, which yields $u_r|_{r\!=\!0}\!=\!0$ and $\partial_r u_x|_{r\!=\!0} \!=\! 0$. We use the Womersley solution~\cite{varghese2007womersleyfischer,whittaker2010energetics_WOJFM,vishwanathan2021inertial_WOJFM,pande2023oscillatory_WOAPS} for the flow field at the inlet to model the unsteady flow imposed by the deforming SI lumen.

The flow profile imposed at the inlet is 
\begin{equation}
u(r,x\!=\!0,t) = (1 - r^2) + A\sin(\omega^\ast t) \bigg\{1 - \frac{J_0(i^{3/2}\alpha r)}{J_0(i^{3/2}\alpha)}\bigg\},
\label{eq:womersley}
\end{equation}
where, $\omega^\ast\!=\!\omega R/U$ is the nondimensional angular frequency, and $\omega \!=\! 2 \pi f$ where $f$ is the frequency of peristalsis, and $T=1/f$ is the period. $A$ is the amplitude, $J_0$ is the Bessel function of the first kind, and $\alpha \!=\! R \sqrt{\omega/\nu}$ is the Womersley number. The Womersley number represents the ratio of the inertial forces induced by the pulsations to the viscous forces. It is straightforward to obtain a relationship between the Womersley and the Reynolds number $\alpha^2 \!=\! \omega^\ast \mathrm{Re}$. The value of peristaltic amplitude is taken to be $A\!=\!1$. 

Equation~\eqref{eq:womersley} physically models a localized pulsatile forcing at the inlet that induces fluctuations to the flow profile downstream. This approach is typically used to model a variety of biological flows, for instance, in the small intestine, blood flow, and in cellular flows ~\cite{campbell_wom,wei2019analysis_wom,pereira2013evaluation_wom,lim2015flow}. The initial condition for the fluid flow is a fully developed parabolic flow profile $u(r,x,t\!=\!0) \!=\! (1 \!-\! r^2)$. 
Since time is nondimensionalized with the advection timescale, we define a nondimensional oscillation period $T^* = TU/R$. 

We next discuss the boundary and initial conditions of the scalar species. The boundary conditions for the concentration of bacteria and nutrients at the inlet of the domain are $B(r,x=0,t) \!=\! 0$ and $N(r,x=0,t) \!=\! 1$, respectively. The choice of the boundary condition for the nutrients at the inlet models the inlet as an upheld sustained source of high nutrient concentration, in physiologically relevant timescales such as the digestion interval~\cite{codutti2022changing, kastl2020structure}. The bacterial boundary condition at the inlet is grounded on the choice of the CV we investigate, where we assume the bacterial concentration in the preceding unit domain is well mixed and does not contribute to the bacterial concentration within the CV. Axisymmetric boundary conditions are used for bacterial and nutrient concentrations at the axis ($r\!=\!0$) of the domain, which yields $\partial_r B|_{r\!=\!0} \!=\! \partial_r N|_{r\!=\!0} \!=\! 0$. 

The boundary condition at the bottom wall with villi and the crypts is important because physiologically, nutrients are absorbed in this region. We use two kinds of boundary conditions for the nutrients at the bottom wall. Firstly, we use an absorption boundary condition that is first-order with nutrient concentration, such that 
\begin{equation}
    \frac {1}{\text{Pe}}\vec{\nabla} N \cdot \hat{\eta} \!=\! - \beta N \! \!\quad \text{on } S,
    \label{eq:abs1}
\end{equation}
where $\hat{\eta}$ is the generalized outward pointing normal at any arbitrary location in the luminal surface $S$ and $\beta = \frac{\lambda}{U}$ is the dimensionless host absorption rate, with $\lambda$ being the wall permeability~\cite{ishikawa2011transport}. The dimensionless absorption rate can be interpreted as the ratio of advection timescale to the host absorption timescale $\beta \!=\! \tau_\text{adv}/\tau_\text{abs}$, where $\tau_\text{abs}\!=\! R/\lambda$.

We also explore a physiological scenario of nutrient-dependent absorption boundary condition in Sec.~\ref{sec:nutrient-absorb}, that follows the Michaelis--Menten type kinetics~\cite{michaelis1913kinetik, gorboulev2012na_ABR_N_DEPENDENT,taghipoor2012mathematical}, given as
\begin{equation}
    \frac {1}{\text{Pe}}\vec{\nabla} N \cdot \hat{\eta} \!=\! - \beta \frac{N}{\frac{N}{{N_\text{abs}}} +1} \! \!\quad \text{on } S.
    \label{eq:abs2}
\end{equation}
Here $N_\text{abs}\!=\!0.1$ serves as the cutoff that characterizes the dependence of the absorption on the nutrient concentration. For $N \!\gg \! N_\text{abs}$, the absorption flux becomes constant, while for $N \!\ll \! N_\text{abs}$, the expression reduces to the first-order absorption flux given by Eq.~\eqref{eq:abs1}.
 
A no-flux boundary condition is imposed for bacteria at the bottom surface $S$, which includes both the villi and the crypts. Outflow or zero normal gradient conditions are used for both the scalar species at the outlet of the domain $\vec{\nabla} B \cdot \hat{x}|_{x\!=\!\Gamma} \!=\! \vec{\nabla} N \cdot \hat{x}|_{x\!=\!\Gamma} \!=\! 0$. 

We next write the initial condition for the scalar species. The initial conditions for the bacterial concentration is $B(r,x,t\!=\!0)\!=\!1$ for $x\!>\!0$, that is inside the domain, while the $B(r,x\!=\!0,t\!=\!0)\!=\!0$ is prescribed at the inlet. The initial condition for nutrient concentration is $N(r,x,t\!=\!0)\!=\!0$ for $x\!>\!0$ and $N(r,x\!=\!0,t\!=\!0)\!=\!1$ at the inlet.

We numerically solve Eqs.~\eqref{eq:mass}-\eqref{eq:momentum} and Eqs.~\eqref{eq:nutrients}-\eqref{eq:bacteria} using a parallel spectral element approach~\cite{nek5000,deville2002high} that has been used extensively to study a broad range of fluid flow and reaction-advection-diffusion systems, including transport around bacterial biofilms~\cite{tai2022social}, chaotic Rayleigh-B\'enard convection~\cite{paul2003pattern}, and front propagation~\cite{mukherjee:2022,mukherjee2019velocity,mukherjee2020propagating}. Our approach utilizes a semi-implicit operator scheme that is third-order accurate in time and exponentially convergent in space. Our mesh consists of 6116 second-order quadrilateral elements, generated in GMSH~\cite{gmsh}, and is shown in Fig.~\ref{fig:fig1}(b).  We have used a 5th-order Lagrangian interpolation polynomial for the spatial discretization, which we found to be sufficient to resolve the fluid flow and the scalar fields. We first evolve the flow field with a typical time step of $\Delta t = 10^{-4}$ for 228000 steps, and ensure the initial transients in the flow field have decayed. It is within this flow field that we initiate the scalar fields of $B$ and $N$, using a typical time step of $\Delta t = 10^ {-4}$, and study the evolution of bacterial and nutrient concentrations. The flow simulations were run for 4 hours, while the scalar simulations were run for 20-40 hours with 256 processors on the Nova cluster at Iowa State University. The scalar fields are initiated, in all cases, when the phase of oscillation of the inlet flow profile is $\theta = \omega^* t = \pi/2$, corresponding to $t=T^*/4$, in Eq.~\eqref{eq:womersley}.
\subsection{Parameters and characteristic timescales}

\label{sec:params-timescales}
We summarize the key dimensional parameters of the problem, with the corresponding sources, in Table~\ref{table:tab1}.

\begin{table}[h!]
\centering
\large
\resizebox{1.0\columnwidth}{!}{
 \begin{tabular}{|c| c| c|} 
   \hline 
\textbf{Parameter} & \textbf{Value} & \textbf{Reference}\\ \hline
Maximum flow speed at inlet & $ 0.1 \ \mu\text{m}/\text{s} \leq U \leq 10^3 \mu\text{m/s}$ & \cite{wong2023fluid,cremer2016effect,codutti2022changing,ishikawa2011transport}\\ \hline
Radius of SI & $R =  1.5 \times 10^{-2}$~m &  \cite{helander2014surfacesi}\\ \hline
Height of villi & $ l_v=0.1 R $ &\cite{kiela2016physiologyvilli, moog1981lining} \\ \hline
Width of villi & $ w_v=1.25 \times 10^{-2} R $ &\cite{lim2015flow,winne1989effect_villosity} \\ \hline
Width of crypt & $ w_c=w_v  $ &\cite{wang2017three_brassure,winne1989effect_villosity} \\ \hline
Wall permeability & $\lambda = 1 \times 10^{-6}$~m/s & \cite{moxon2016silico,codutti2022changing,ishikawa2011transport}\\ \hline
 %Bacterial concentration scale & $ B_0 =  1.7 \times 10^{-14} \ \text{mol}/\text{m}^3 $ &  \cite{codutti2022changing}\\ \hline
Bacterial concentration scale & $ B_0 =10^{4}\ \mathrm{cells/mL}=$  $1.7 \times 10^{-17}$~M &  \cite{codutti2022changing,ishikawa2011transport}\\ \hline
% Nutrient concentration scale & $ N_0 =  100 \ \text{mol}/\text{m}^3 $ &  \cite{codutti2022changing}\\ \hline
Nutrient concentration scale & $ N_0 =  0.1$~M &  \cite{codutti2022changing,ishikawa2011transport}\\ \hline
Diffusion coefficient & $ D =  2 \times 10^{-9} \text{m}^2/\text{s}$ &  \cite{codutti2022changing}\\ \hline
Bacterial growth rate & $ \gamma_B =  2 \times 10^{-3}\  \text{s}^{-1}$ &  \cite{codutti2022changing,ishikawa2011transport}\\ \hline
Nutrient depletion rate & $ \gamma_N =  2 \times 10^{-14} \ \text{s}^{-1}$ &  \cite{codutti2022changing,ishikawa2011transport}\\ \hline
Nutrient concentration cutoff %for depletion/growth/absorption 
& $\bar{N}=N_\text{abs} \approx  0.1$ &  \cite{codutti2022changing,ishikawa2011transport,cremer2016effect}\\ \hline
Pulsatile frequency & $f =0.1 \ \text{s}^{-1} $ &  \cite{codutti2022changing,huizinga2015motor}\\ \hline
Gastric emptying timescale & $T_G \approx 121 $~min &\cite{camilleri2012performancet50,wyatt2021postprandial_t50}  \\ \hline
 
 \end{tabular}}
 \caption{List of dimensional parameters used in the study with corresponding sources.}
 \label{table:tab1}
\end{table}

Before proceeding further, it is useful to cast the combined nutrient-bacterial dynamics in the small intestine using different transport timescales. These timescales are obtained from the governing equation and help us answer several biologically relevant questions. For instance, under what conditions can bacterial growth overcome advective removal? Does nutrient absorption by the intestinal wall restrict bacterial growth, or can bacteria consume a substantial fraction of the available nutrients before absorption occurs? The timescales, described below and summarized in Table~\ref{tab:timescale_summary}, provide us with a framework for addressing these questions by identifying the temporal hierarchy of the governing physical processes. 

The advective transport timescale $\tau_\text{adv} \!=\! R/U$ characterizes the time taken by the species to traverse a spatial extent equal to the radius, where we have used the maximum inlet velocity of the bulk flow as the characteristic flow speed $U$. The timescale of peristalsis can be obtained from the frequency of the Womersley solution employed at the inlet and is equivalent to $T=1/f$. The oscillations are expected to be significant when the nondimensional time period $T^* = T/\tau_\text{adv} \sim \mathcal{O}(1)$. However, in the cases we study, we find $T^* \ll 1$, which implies the oscillatory effects are effectively averaged out and do not directly impact the transport dynamics.

A diffusive transport timescale can be defined as $\tau_\text{diff}=R^2/D$, which characterizes the time taken by the species to traverse the same distance by molecular diffusion. The ratio of $\tau_\text{diff}$ to $\tau_\text{adv}$ is equivalent to the P\'eclet number $\mathrm{Pe}$,  defined in Eq.~\eqref{eq:peclet}. A nutrient-dependent timescale of bacterial growth can be obtained from Eq.~\eqref{eq:bacteria}, and is equivalent to:
\begin{equation}
     \tau_{B} = \frac{\bar{N} + N}{\gamma_B N}.
     \label{eq:bact_growth}
\end{equation}

Since bacterial growth is nutrient dependent, it is useful to introduce a ``local'' Damk\"ohler number, which is equivalent to the ratio of the advective timescale to the bacterial growth timescale
\begin{equation}
    \mathrm{Da}_{\text{loc},B} = \frac{\tau_\text{adv}}{\tau_B} = \gamma_B\frac{R}{U}  \frac{N}{\bar{N}+N} = \mathrm{Da}_B  \frac{N}{\bar{N}+N} 
    \label{eq:localDaB}
\end{equation}
and quantifies the competition between advective transport and nutrient-dependent bacterial growth timescale. The global bacterial Damk\"ohler number, defined using the intrinsic bacterial growth rate, is given by Eq.~\eqref{eq:globalDa}. It is useful to note that this local description of the Damk\"ohler number, given by Eq.~\eqref{eq:localDaB}, is the global bacterial Damk\"ohler number $\mathrm{Da}_B$, scaled by the nutrient availability.

For nutrients, we can define a local nutrient depletion timescale from the dimensional form of Eq.~\eqref{eq:nutrients}, 
\begin{equation}
    \tau_N = \frac{\bar{N}+N}{\gamma_N B}\frac{N_0}{B_0}
    \label{eq:timescale-N-1}
\end{equation}
Equation~\eqref{eq:timescale-N-1} is again a function of the available nutrients in the control volume. A local description of the Damk\"ohler number related to nutrients can be defined as the ratio of the advective timescale to this timescale of nutrient depletion,
\begin{equation}
    \mathrm{Da}_{\text{loc},N} = \frac{\tau_\text{adv}}{\tau_N} = \gamma_N\frac{R}{U}\frac{B_0}{N_0}\frac{B}{\bar{N}+N} = \mathrm{Da}_N \frac{B}{\bar{N}+N}.
\end{equation}
This local description of Damk\"ohler number quantifies the competition of nutrient depletion rate and advective clearance as a function of available nutrients in the domain.

To quantitatively describe the competition between nutrient depletion and bacterial proliferation, we introduce a nutrient-bacteria coupling ratio, \(\kappa\), defined as the ratio of the global nutrient and bacterial Damk\"ohler numbers:
\begin{equation}
    \kappa = \frac{\text{Da}_N}{\text{Da}_B} = \frac{\gamma_N B_0}{\gamma_B N_0}.
    \label{eq:kappa}
\end{equation}
The nutrient-bacteria coupling ratio is a global parameter that quantifies the relative strength at which nutrients are depleted by the bacteria compared to their own growth rate. $\kappa \ll 1$ corresponds to regimes where bacterial growth dominates the rate at which they deplete the available nutrients. This can result from increasing the available nutrient concentration $N_0$, or enhancing $\gamma_B/\gamma_N$, which characterizes how efficiently the nutrients are converted to bacterial biomass, and is thus related to nutrient quality. On the other hand, $\kappa \gg 1$ indicates that nutrients are depleted faster by the bacteria than they can grow.

Physiologically, the value of $\kappa$ can indicate the composition of the ingested meal, the ease with which it is converted to bacterial biomass. $\kappa$ can also depend on the bacterial concentration $B_0$, which is known to vary along the intestinal tract~\cite{donaldson2016gut}. Previous studies have reported a range of values of $\kappa$. For instance, estimating based on the Damk\"ohler number ratio yields {$\kappa = 2.36 \times 10^{-6}$} for SI~\cite{codutti2022changing} and $\kappa = 1.37$ for colon~\cite{cremer2016effect}.

An useful identity can be obtained by adding Eq. ~\eqref{eq:nutrients} and Eq.~\eqref{eq:bacteria} after multiplying the latter with $\kappa$:
\begin{equation}
    \frac{\partial (N + \kappa  B)}{\partial t} + \vec {u}\cdot\vec{\nabla} (N + \kappa B) = \frac{1}{\mathrm{Pe}} \nabla^2 (N+ \kappa B),   
    \label{eq:n+kappa_b}
\end{equation}
where $\kappa B$ is the converted bacterial biomass from the nutrients. Equation~\eqref{eq:n+kappa_b} indicates that the sum of free nutrients available for bacteria and the converted fraction $c=N+\kappa B$ remains invariant under the reaction and evolves as a passive scalar by advection and diffusion. Indeed, with the prescribed inlet boundary conditions of $N(r,x=0,t)=1$ and $B(r,x=0,t)=0$, we expect that at steady state the sum will approach the value of unity $c\to 1$. However, incorporating nutrient absorption in the boundary alters this description, since nutrients are also lost to the host. Nevertheless, a useful constraint can be obtained linking the nutrient and bacterial concentration at steady state, with 
\begin{equation}
    N + \kappa B \approx 1.
    \label{eq:constraint}
\end{equation}
Employing this identity, the nutrient depletion timescale, given by Eq.~\eqref{eq:timescale-N-1}, reduces to 
\begin{equation}
    \tau_N \approx \frac{\bar{N}+N}{\gamma_B(1-N)}
    \label{eq:timescale-N}
\end{equation}

Finally, we can obtain a timescale of nutrient absorption by the SI. Using the first-order absorption flux Eq.~\eqref{eq:abs1}, we obtain the absorption timescale
\begin{equation}
    \tau_\text{abs} = \frac{R}{\lambda}.
    \label{eq:t_abs}
\end{equation}
Nutrient-dependent absorption kinetics Eq.~\eqref{eq:abs2} yields the nutrient-dependent timescale
\begin{equation}
    \tau_{\text{abs},N} = \frac{R (1+N/N_\text{abs})}{\lambda} = \tau_\text{abs}(1+\frac{N}{N_\text{abs}}).
    \label{eq:t_absN}
\end{equation}
It is useful to note that $\tau_\text{abs}\!=\!\tau_{\text{abs},N}$ when $N \!\ll\! N_\text{abs}$.

Table~\ref{tab:timescale_summary} summarizes the characteristic timescales governing the coupled transport, growth, depletion, and absorption processes. Their relative magnitudes, expressed through the corresponding nondimensional parameters, provide the framework used to organize and interpret the simulation results.

\begin{table*}[t!]
\centering
\renewcommand{\arraystretch}{1.35}

\begin{tblr}{
    width=\textwidth,
    colspec={
        |Q[c,m,wd=0.20\textwidth]
        |Q[c,m,wd=0.22\textwidth]
        |Q[c,m,wd=0.30\textwidth]
        |Q[c,m,wd=0.20\textwidth]|
    },
  %  hlines,
    vlines,
    row{1}={font=\bfseries}
}

 \hline

\textbf{Characteristic timescale}
&
\textbf{Expression}
&
\textbf{Typical estimates in the SI}
&
\textbf{Associated result section}
\\ \hline

Advective transport
&
$\displaystyle \tau_{\mathrm{adv}}=\frac{R}{U}$
&
$\displaystyle 15   \ \text{s} \leq\tau_{\mathrm{adv}}\le 15 \times 10^3\ \text{s}$
&
\ref{sec:results}~C
\\ \hline

Diffusive transport
&
$\displaystyle \tau_{\mathrm{diff}}=\frac{R^{2}}{D}$
&

$\displaystyle \tau_{\mathrm{diff}} = 11.25 \times 10^4\ \text{s} $
&
\ref{sec:results}~B
\\ \hline

Peristaltic oscillation
&
$\displaystyle T=\frac{1}{f}$
&

$\displaystyle  T = 10 \ \text{s}$
&
\ref{sec:results}~B
\\ \hline

Bacterial growth
&
$\displaystyle
\tau_{B}
=
\frac{\bar{N}+N}{\gamma_{B}N}$
& 

$\displaystyle 
\tau_{B} \geq 550\ \text{s}$
&
\ref{sec:results}~D
\\ \hline

Nutrient depletion
&
$\displaystyle
\tau_{N}
=
\frac{\bar{N}+N}{\gamma_B(1-N)}$
&
$\displaystyle
 \tau_{N} \geq 50\ \text{s}$
& \ref{sec:results}~D

\\ \hline

First-order nutrient absorption
&
$\displaystyle
\tau_{\mathrm{abs}}
=
\frac{R}{\lambda}$
&
$\displaystyle
\tau_{\mathrm{abs}} = 15\times 10^3 \ \text{s} $
&
\ref{sec:results}~E
\\ \hline

Nutrient-dependent absorption
&
$\displaystyle
\tau_{\mathrm{abs},N}
=
\tau_\text{abs}
\left(1+\frac{N}{N_{\mathrm{abs}}}\right)$
& 
$\displaystyle
\tau_{\mathrm{abs}}\leq \tau_{\mathrm{abs},N}\leq 11\tau_{\mathrm{abs}}$
&
\ref{sec:results}~E
\\ \hline
\end{tblr}
\caption{Summary of the characteristic timescales governing bacterial and nutrient transport in the small intestine. For each timescale we list its definition, a representative estimate based on the parameters used in this study, and the results section in which it is most relevant. The ratios among these timescales define the nondimensional parameters used to interpret the simulation results.}
\label{tab:timescale_summary}
\end{table*}

\section{Results and Discussion}
\label{sec:results}
\subsection{Comparison of transport timescale}

\begin{figure}[h!]
    \centering
   % \makebox[\linewidth][c]{\textbf{Timescale framework}} 
    
    %\vspace{0.4cm}
   
    \includegraphics[width=1.0\linewidth]{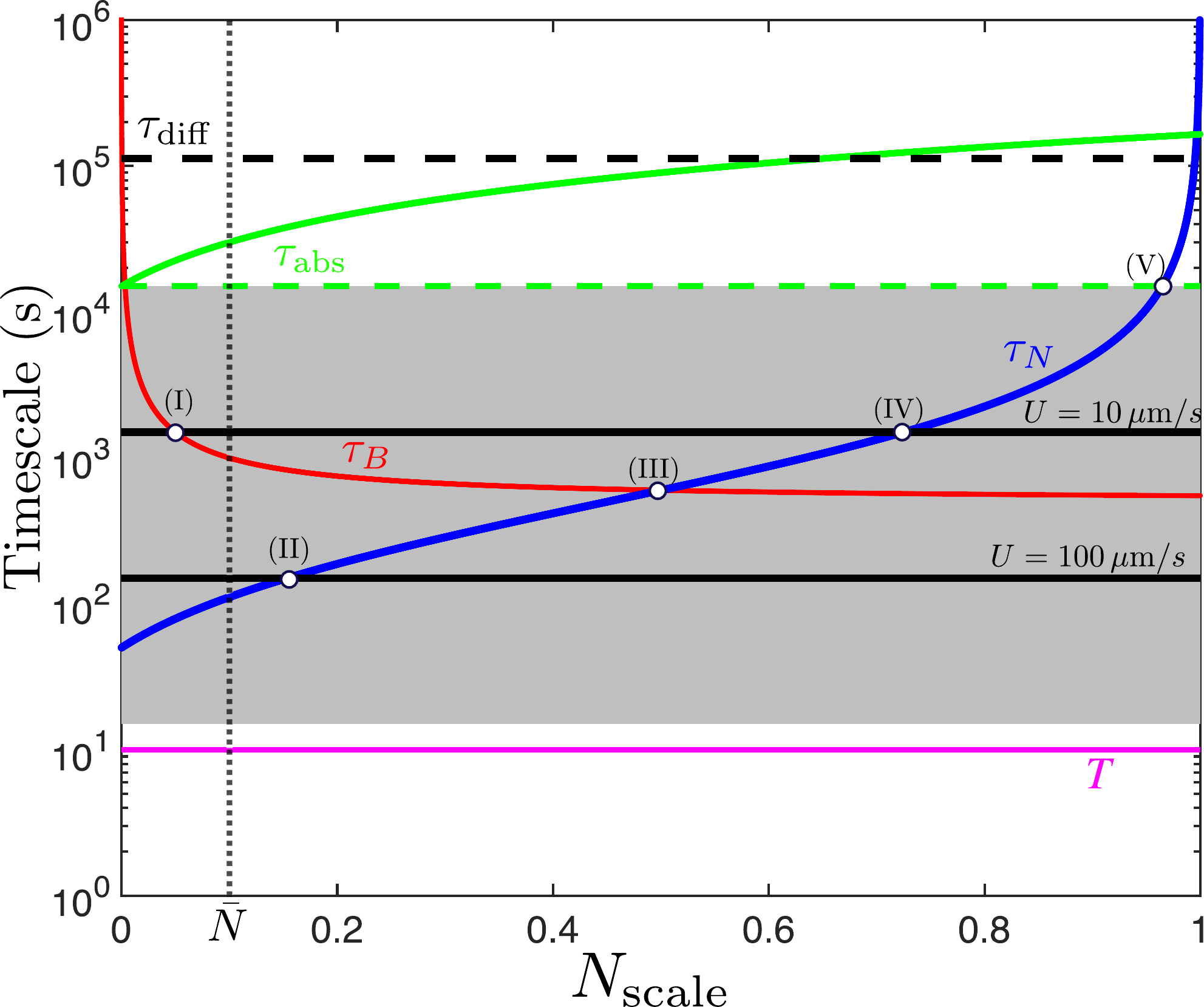}
    \caption{A comparison of transport timescales plotted against characteristic nutrient scale $N_\text{scale}$. The vertical axis scales logarithmically. The dotted vertical line indicates the nutrient-limitation cutoff $\bar{N}$. $\tau_\text{adv}$ is shown by a gray shaded area region, and two black horizontal lines correspond to $U=10 \ \mu$m/s and $U=100 \ \mu$m/s. The bacterial growth timescale $\tau_B$ is shown by a solid red curve, while the nutrient depletion timescale $\tau_N$ is shown by the solid blue curve. The diffusion timescale $\tau_\text{diff}$ is indicated by the dashed black horizontal line. The peristalsis timescale $T$ is shown by the solid magenta line. The absorption timescales are shown by green, with the dashed horizontal line indicating a constant absorption $\tau_\text{abs}$ and the solid curve indicating nutrient-dependent absorption $\tau_{\text{abs},N}$. The numbered intersection points between the curves are discussed in the paper.}  
    \label{fig:timescale}
\end{figure}

Figure~\ref{fig:timescale} plots the transport timescales as a function of the characteristic nutrient scale $N_\text{scale}$. The solid red line shows the bacterial growth timescale $\tau_B$ as a function of $0 \leq N_\text{scale} \leq 1$. The nutrient-limitation cutoff $\bar{N}$ is shown by the vertical dashed line. As expected from Eq.~\eqref{eq:bact_growth}, when nutrient availability is poor, $N_\text{scale} \ll \bar{N}$, the timescale for bacterial growth is large $\tau_B \sim \bar{N}/(\gamma_B N_\text{scale})$, and it decreases as nutrients become more available. For $N \gg \bar{N}$, the growth timescale becomes constant $\tau_B \approx 1/\gamma_B$.

The variation of nutrient depletion timescale $\tau_N$ with $N_\text{scale}$ is shown by the solid blue curve. From Eq.~\eqref{eq:timescale-N}, for $N_\text{scale} \ll \bar{N}$, $\tau_N \sim \frac{1}{\gamma_B}\bar{N}/(1-N_\text{scale})$, while in the nutrient-rich regime, $N_\text{scale} \gg \bar{N}$, $\tau_N \sim \frac{1}{\gamma_B}N_\text{scale}/(1-N_\text{scale})$. As $N_\text{scale}\to 1$ in the nutrient-rich regime, the depletion timescale $\tau_N \to \infty$, indicating high nutrient availability but correspondingly a negligible amount of bacterial biomass, since from Eq.~\eqref{eq:constraint}, $\kappa B \to 0$. The intersection of $\tau_N$ and $\tau_B$ is indicated by a circle numbered (III), which corresponds to a crossover point where growth and depletion match.

The nutrient absorption timescales are indicated by the green curves. The dashed horizontal green line indicates a constant absorption $\tau_\text{abs}$. $\tau_\text{abs}$ intersects with $\tau_N$ at the crossover point (V), where the timescales become comparable. The solid green curve indicates nutrient-dependent absorption $\tau_\text{abs}$ from Eq.~\eqref{eq:t_absN}. For $N_\text{scale} \ll N_\text{abs}$, the absorption timescales become comparable.

The gray shaded region indicates the range of physiologically realistic advection timescale $\tau_\text{adv}=R/U$ in the SI. The characteristic flow speed is varied between physiological values of $0.1 \ \mu \text{m/s} \leq U \leq 10^3 \ \mu \text{m/s}$. We refer to the characteristic flow speed as ``fast'' or ``slow'' by comparing the advection and reaction timescales. For instance, we consider a flow to be fast when $\mathrm{Da}_{\text{loc},B} \lesssim 1$ and $\mathrm{Da}_{\text{loc},N} \lesssim 1$. Similarly, fluid flow is slow compared to the reaction when $\mathrm{Da}_{\text{loc},B} \gtrsim 1$ and $\mathrm{Da}_{\text{loc},N} \gtrsim 1$. We highlight two cases with $U=10 \ \mu$m/s and $U=100 \ \mu$m/s by solid black horizontal lines in the plot. The case with $U=10 \ \mu$m/s intersects with the $\tau_B$ and $\tau_N$ curves at (I) and (III) respectively, indicating points where the advection timescale becomes comparable to growth and depletion, respectively. The case with $U=100 \ \mu$m/s yields a smaller timescale and intersects with $\tau_N$ curve at (II). The dashed horizontal line indicates the diffusion timescale $\tau_\text{diff}$. In the parameter regime discussed in the paper, $\tau_\text{diff} \ll \tau_\text{adv}$, resulting in $\text{Pe} \gg 1$. 

 The relative magnitude of the timescales sheds light on the dominant transport mechanism under different regimes, and we refer back to Fig.~\ref{fig:timescale} while discussing our numerical results. It is important to note that several assumptions are implicit in the description of the timescale plot. For instance, the flow field is treated as uniform, and the radial variations and boundary effects are ignored, whereas these are fully resolved in the 2D axisymmetric simulations. The absorption is treated as a volumetric timescale, even though it is a surface phenomenon, implemented as a boundary condition in the simulations. The presence of crypts and villi in the bottom surface may also lead to deviations from the simplified timescale description. Nonetheless, the timescale plot allows us to develop qualitative insights into the system, and complements the numerical simulations presented in the rest of the paper.

It is interesting to put the timescale description into perspective in light of the boundary condition, as the nutrients are brought in from the inlet of $N=1$. The diffusion timescale is among the largest of the timescales in Fig.~\ref{fig:timescale}, implying molecular diffusion is among the least dominant mechanisms controlling the transport dynamics of nutrients and bacteria $\tau_\text{diff} < \tau_N$ and $\tau_\text{diff} < \tau_B$. The advection timescale spans a range of physiological values and covers two important regimes. When the flow is fast compared to the reaction (near the bottom border of the gray shaded region), $\tau_\text{adv} \ll \tau_N$ and $\tau_\text{adv} \ll \tau_B$, indicating advective clearance dominates nutrient depletion by bacteria and their growth. In this regime, $\mathrm{Da}_{\text{loc},B} \ll 1$, $\mathrm{Da}_{\text{loc},N} \ll 1$, and bacteria are washed out of the domain while nutrients are brought in from the inlet. Similarly, in the regime where the flow is slow compared to the reaction, $\tau_\text{adv} \gg \tau_N$, $\tau_\text{adv} \gg \tau_B$, and correspondingly, $\mathrm{Da}_{\text{loc},B} \gg 1$ and $\mathrm{Da}_{\text{loc},N} \gg 1$. In this regime, bacterial growth is substantial as their growth rate and the rate at which they deplete available nutrients are large. $\tau_B$ decreases as nutrients are supplied from the inlet but saturates when the concentration exceeds $\bar{N}$. $\tau_N$ increases with increasing nutrient concentration and diverges at high nutrient concentration $\tau_N \to \infty$. Finally, the absorption timescale is faster than diffusion but slower than the other timescales, and enters the dynamics when large concentrations of nutrients are delivered in the domain by advection. The intermediate cases and the crossover points of the different timescales will be discussed in the context of the numerical results that follow.

\subsection{Fluid flow field}
\begin{figure}[h!]
    \centering

    \includegraphics[width=1.0\linewidth]{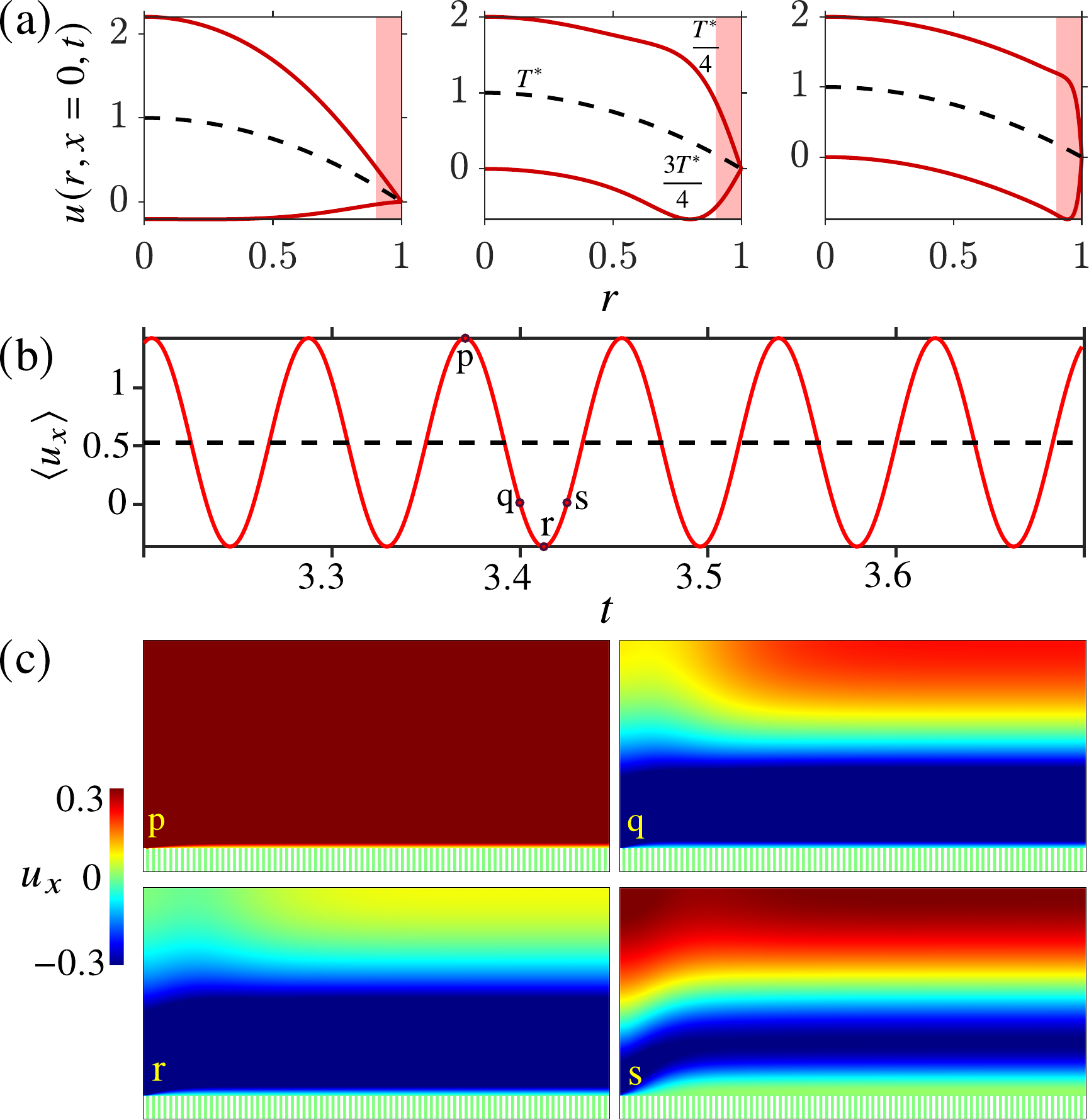}
    \caption{Fluid flow profile used in the study. (a) The Womersley flow profile prescribed at the inlet Eq.~\eqref{eq:womersley} is plotted against the radius for three different frequencies. The solid red curves show the variation of $u(r,x=0,t)$ at different time instants. The dashed curve is the parabolic flow profile, in the absence of pulsations, for reference. The shaded region corresponds to the villi and crypts. The three panels correspond to three frequencies of $f=0.01$~Hz, $f=0.1$~Hz, and $f=1$~Hz, respectively. (b) Spatially averaged axial velocity, $\langle u_x \rangle$ as a function of time. The mean value of the bulk flow speed is indicated by the dashed line. 
    (c) The color contour of the axial component of velocity ${u_x}$, with arrows indicating the local flow direction, plotted at four representative times labeled p, q, r, and s, in panel (b).}
    \label{fig:womersley}
\end{figure}
We now discuss the unsteady fluid flow profile used in the simulations. Figure~\ref{fig:womersley} shows the flow field obtained by solving Eqs.~\eqref{eq:mass}-\eqref{eq:momentum}, using an unsteady Womersley boundary condition in the inlet of the domain described by Eq.~\eqref{eq:womersley}. 

As evident from Eq~\eqref{eq:womersley}, the axial component $u(r,x=0,t)$ consists of a time-independent parabolic flow profile and a time-dependent oscillatory part. This is shown in Fig.~\ref{fig:womersley}~(a), where the dashed curve is the parabolic flow profile at the inlet, while the solid red curves indicate the deviated oscillatory profiles at two different times, corresponding to $t=T^*/4$ and $t=3T^*/4$, corresponding to phases of $\theta=\pi/2$ and $\theta=3\pi/2$, where $T^*=(1/f)(U/R)$ is the dimensionless pulsatile period defined earlier. The gray shaded region corresponds to the spatial range of $r$ occupied by villi. The individual panels correspond to increasing frequencies, with $f=0.01$~Hz, $f=0.1$~Hz, and $f=1$~Hz from left to right, respectively.

The influence of frequency on the flow profile is interesting to note in Fig.~\ref{fig:womersley}~(a). For relatively slower frequencies, yielding a Womersley number $\alpha = R \sqrt{2\pi f/\nu} \ll 1$, the Bessel function term in Eq.~\eqref{eq:womersley} reduces to $1-\frac{J_0(i^{3/2}\alpha r)}{J_0(i^{3/2}\alpha)}
\sim
\frac{i\alpha^2}{4}(1-r^2)$, implying that the parabolic flow profile is maintained at all times within an oscillatory period, shown in the left-most panel in Fig.~\ref{fig:womersley}~(a). Relatively faster oscillations yield $\alpha \gg 1$ and the oscillatory component in Eq.~\eqref{eq:womersley}, yields $A \sin (\omega^\ast t)\left(1 - \frac{J_0(i^{3/2}\alpha r)}{J_0(i^{3/2}\alpha)}\right) \sim A \sin (\omega^\ast t)$. In this regime, imposing the no-slip boundary condition at $r=1$, the dimensionless boundary layer induced by the inlet profile scales as $\delta \sim O\!\left(1/\alpha\right)$~\cite{acheson1990elementarystokes,white2006viscous}. This regime is shown in the middle and rightmost panels in Fig.~\ref{fig:womersley}~(a).

We use the physiologically relevant frequency of $f=0.1$~Hz for this study~\cite{codutti2022changing,mcquilken2024gutfrequency}, which corresponds to the inlet flow profile shown in the middle panel of Fig.~\ref{fig:womersley}~(a). This yields a Womersley number of $\alpha = 11.8$, resulting in a plug-like core of the inlet profile with an oscillating boundary layer of thickness $\delta \sim \mathcal{O}(10^{-1})$. Interestingly, the boundary layer thickness of the inlet flow profile is comparable to the villus height $\mathcal{O}(l_v)$, which is around 10\% of the SI radius~\cite{kiela2016physiologyvilli, moog1981lining}. 

We plot the spatially averaged magnitude of the axial flow component $\langle u_x \rangle$ as a function of time in Fig.~\ref{fig:womersley}~(b), for the case of $f=0.1$~Hz (middle panel in Fig.~\ref{fig:womersley}~(a)). The spatial average of a quantity of interest $\phi(r,x,t)$, in the axisymmetric formulation yields $\langle \phi\rangle (t)= \frac{\int_0^L\int_0^R \phi(r,x,t) \times 2 \pi r drdx}{\int_0^L\int_0^R2 \pi r drdx}$. The dashed horizontal line corresponds to the mean value of $\bar{u}_x=0.53$. It is important to note that this mean value quantifies the time-averaged bulk flow in the domain, integrated over one phase, that is $\bar{u}_x =\frac{1}{T} \int_{0}^{T}\langle u_x \rangle(t) dt$, and remains invariant with the choice of frequency. The value of $\bar{u}_x=0.53$, obtained from simulations, is slightly larger than $\bar{u}_x=1/2$, expected for a parabolic Poiseuille flow profile in a cylinder, because of the presence of crypts and villi in the domain. The peaks and troughs in the temporal variation of $\langle u_x \rangle (t)$ indicate periodic backflow and forward flow induced by the inlet condition, on top of the spatiotemporal mean $\bar{u}_x$.

We next plot the color contours of $u_x(r,x,t)$ at four representative time instances in Fig.~\ref{fig:womersley}~(c). The time instances correspond to extrema (points p and r), and $\langle u_x \rangle =0$ (points q and s) indicated in Fig.~\ref{fig:womersley}~(b). Towards the centerline of the domain, $0 \lesssim r \lesssim 1/2 $, the velocity is positive in magnitude, on average, indicated by red and yellow. The backflow, or negative magnitude of $u_x$ occurs at $1/2 \lesssim r \lesssim 0.9 $, indicated by blue color. 

It is interesting to note that the spatial range occupied by the crypt and villi, $0.9 \lesssim r \lesssim 1 $, is within the boundary layer, and is unaffected by the pulsations, indicated by the green corresponding to $u_x \approx 0$. Physiologically, these diffusion-dominated locations are known to provide a niche for bacteria to flourish and to house a mucosa lining~\cite{donaldson2016gut,wong2023fluid}. Additionally, the retrograde axial flow above the crypts can recirculate nutrients from the bulk to the crypt interior, enhancing nutrient availability for bacteria.

\subsection{The effect of fluid flow on nutrient and bacterial dynamics}

We now investigate how fluid flow influences the nutrient and bacterial dynamics in the SI. We hypothesize that fluid flow, while inducing advective clearance of bacteria out of the domain also brings in a fresh supply of nutrients supporting bacterial growth, and that the luminal geometry with crypts and villi may protect bacteria from this washout. To test this, we focus on the timescales $\tau_{\mathrm{adv}}$, $\tau_B$, and $\tau_N$, which we vary by changing $U$ over a broad physiologically realistic range, $0.1\leq U\leq10^{3} \mu\mathrm{m/s}$ (See Table I).
\begin{figure}[h!]
    \centering

    \includegraphics[width=1.0\linewidth]{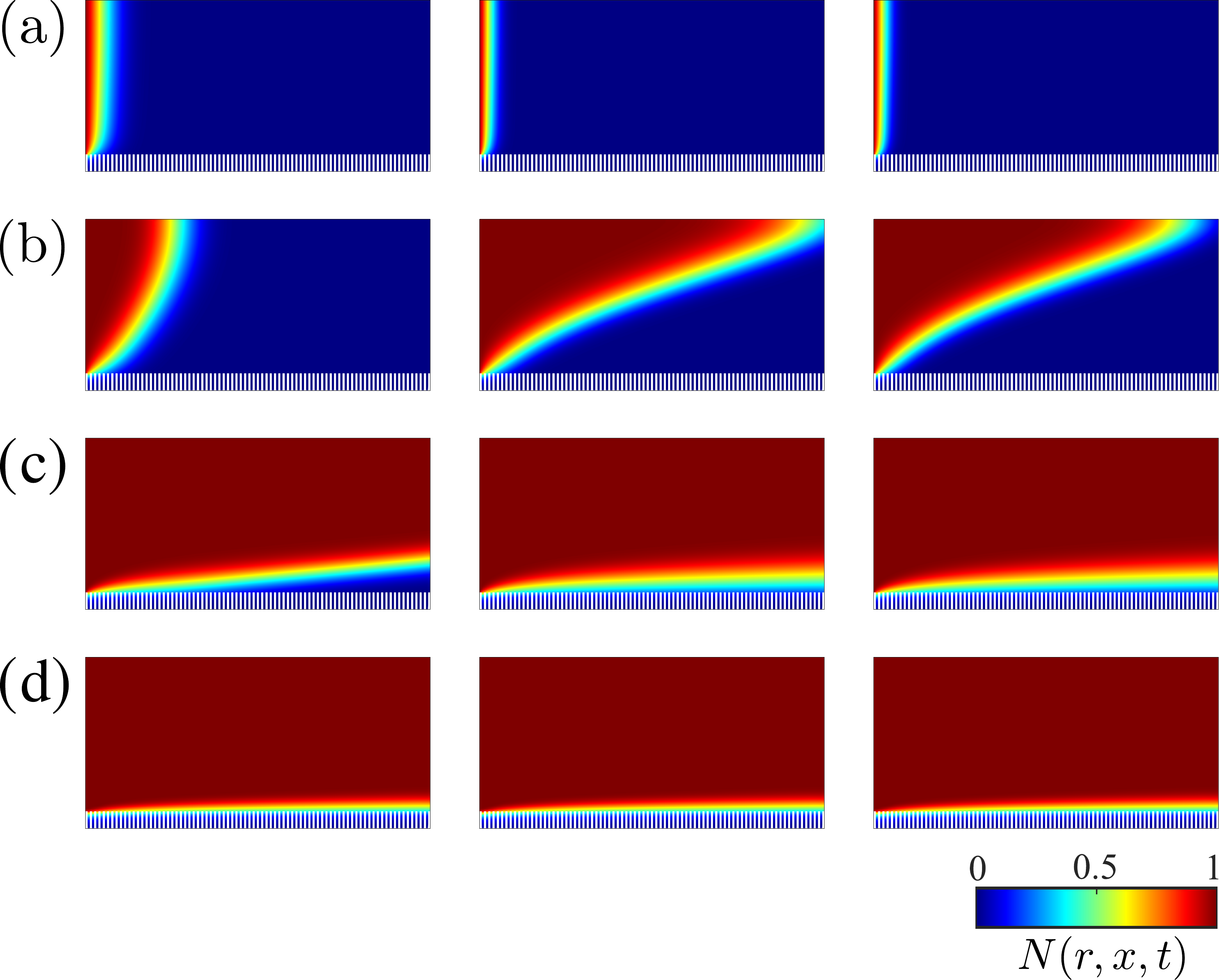}
    \caption{Color contours of nutrient concentration $N(r,x,t)$ shown at four characteristic flow speeds, (a) $U=1$~$\mu$m/s, (b) $U=10$~$\mu$m/s, (c) $U=100$~$\mu$m/s, (d) $U=1000$~$\mu$m/s. Three time instances of $t_G =0.1$, $t_G =2$, $t_G=100$, are shown for each case, with time increasing from left to right.  Other relevant parameters: $0.03 \le \mathrm{Da}_B \le 30$, $\kappa =10^{-3}$, and $\chi  =1$.}
    \label{fig:colormap-N-U}
\end{figure}

Figure~\ref{fig:colormap-N-U} shows the spatiotemporal evolution of the nutrient concentration using color contours of $N(r,x,t)$. The results corresponding to four characteristic flow speeds are shown in panels Fig.~\ref{fig:colormap-N-U}(a)-(d). The colors represent nutrient concentration varying between $N=1$ (red), $N=0$ (blue), with intermediate colors (green and yellow) representing the reaction zone with bacteria in the domain where the nutrients are partially depleted.  

It is interesting to probe how nutrient availability for bacteria and the host is modulated by fluid flow. We find that the nutrient concentration profile for all the cases approach a steady state. Additionally, the shape of the nutrient profile is modulated by the oscillatory flow, such that the profile is stretched by the positive downstream drift in the bulk, and near the crypts, the retrograde drift stretches the profile upstream. From the timescale perspective, the relevant timescales for nutrient evolution are the advection timescale $\tau_\text{adv}$, the nutrient depletion timescale $\tau_N$, and the absorption timescales, highlighted in Fig.~\ref{fig:timescale}.

For slow fluid flow relative to the reaction, $\mathrm{Da}_{\text{loc},N} \gtrsim 1$, shown in Fig.~\ref{fig:colormap-N-U}(a-b), the nutrients concentration does not penetrate from the inlet into the inside of the domain and bacteria feed on the nutrient concentration faster than they are supplied by advection. The nutrient front does not reach the luminal surface, limiting absorption. For fast fluid flow relative to reaction $\mathrm{Da}_{\text{loc},N} \lesssim 1$, shown in Figs.~\ref{fig:colormap-N-U}(c-d), nutrients penetrate deeper into the domain, and are not depleted as rapidly. Absorption enters the dynamics as the nutrient front can reach the villi and crypts.

\begin{figure}[h!]
    \centering

    \includegraphics[width=1.0\linewidth]{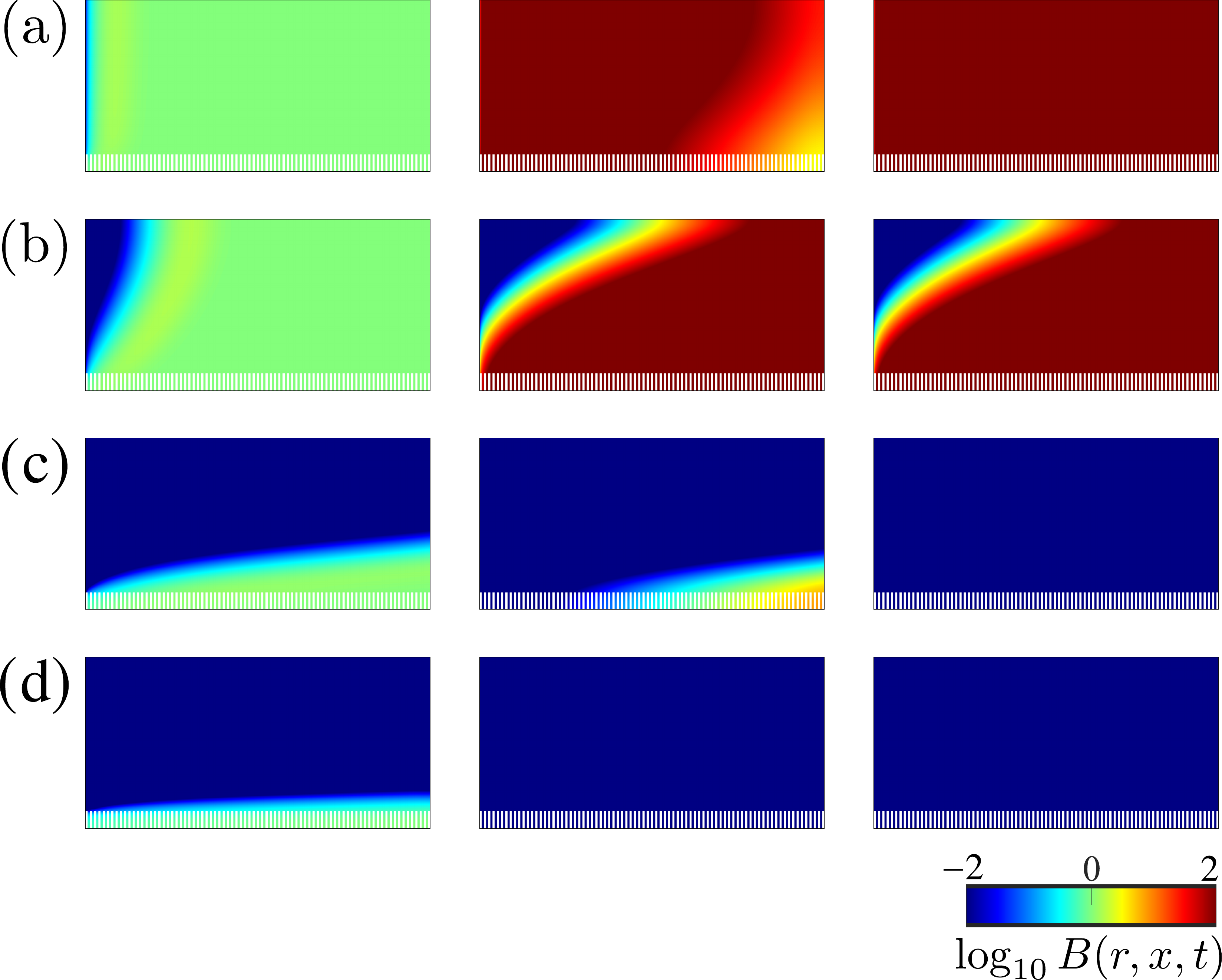}
    \caption{ Color contours of $\log_{10}B(r,x,t)$ shown at four characteristic flow speeds, (a) $U=1$~$\mu$m/s, (b) $U=10$~$\mu$m/s, (c) $U=100$~$\mu$m/s, (d) $U=1000$~$\mu$m/s. Three time instances of $t_G =0.1 $, $t_G =2$, $t_G=100$, are shown for each case with time increasing from left to right. Other relevant parameters: $0.03 \le \mathrm{Da}_B \le Sp30$, $\kappa =10^{-3}$, and $\chi  =1$.
    }
    \label{fig:colormap-B-U}
\end{figure}

We next show the spatiotemporal evolution of the bacterial concentration using color contours of $\log_{10}B(r,x,t)$ in Fig.~\ref{fig:colormap-B-U}. A logarithmic scale is used to clearly depict the bacterial concentration, which becomes substantially larger than baseline, $\log_{10} B = 0$, in some cases.
It is interesting to note that fluid flow has an opposite effect on nutrient and bacterial concentration. While nutrients are brought in from the $N=1$ boundary, bacteria in the domain are washed out, on average, by the fluid flow. The bacterial concentration for all the cases approaches a steady state value. The shape of the profile is once again modulated by the fluid flow. Along with the nutrient depletion timescale $\tau_N$, bacterial dynamics is modulated by the advective timescale $\tau_\text{adv}$ and bacterial growth timescale $\tau_B$.

For slow flow speeds relative to reaction, the bacteria in the domain grow faster than the rate at which they are washed out. This leads to a large magnitude of bacterial growth, starting from the inlet as shown in Fig.~\ref{fig:colormap-B-U}(a-b). Indeed, slow-moving fluid leads to bacterial overgrowth, as they shoot up to $B \sim \mathcal{O}(10^3)$ under certain scenarios. 

The reaction zone, consisting of intermediate concentrations (green), features bacterial concentrations similar to the initial concentration in the bulk, and corresponds to $\log_{10} B \sim 0$. Downstream of the front, bacteria begin growing (yellow), while regions further inside the domain remain unreacted. For instance, in the middle panel of Fig.~\ref{fig:colormap-B-U}(a), the bacteria located in the lower-right corner of the domain grow slowly and get washed out because of a lack of nutrients. At long times,  as nutrients are gradually advected into the domain, the bacterial concentration becomes spatially uniform.

For fast-moving flow relative to the reaction, however, the bacterial concentration is advected out of the domain faster than they can grow, $\tau_\text{adv} \lesssim \tau_B$ and $\mathrm{Da}_{\text{loc},B} \lesssim 1$. This results in negligible steady state bacterial concentration and complete washout for the fastest characteristic velocity studied, as shown in Fig.~\ref{fig:colormap-B-U}(c-d). A transient growth of bacteria in the boundary layer of the crypts and villi is observed in this regime.

\begin{figure}[h!]
    \centering

    \includegraphics[width=1.0\linewidth]{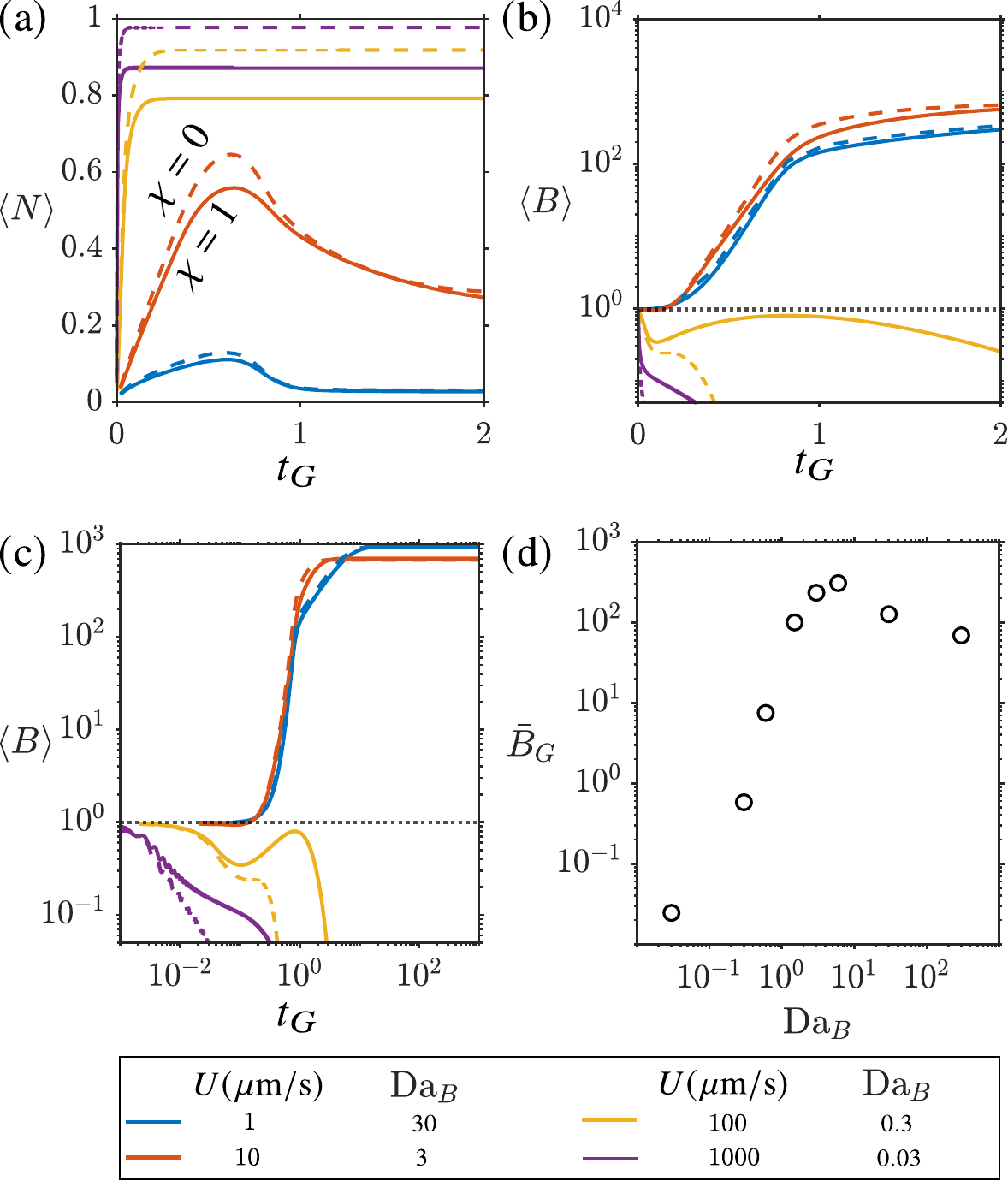}

    \caption{Temporal variations of the spatially averaged nutrient $\langle N \rangle$ and bacterial concentration $\langle B \rangle$ under different flow strengths. The dashed curves correspond to results in the domain without villi and crypts ($\chi = 0$). (a) $\langle N \rangle$ as a function of time. (b) $\langle B \rangle$ as a function of time, plotted with $y$-axis logarithmic. (c) same as (b) over a long time, plotted on logarithmic axes. (d) Bacterial load over the digestion interval $\bar{B}_G$ as a function of $\mathrm{Da}_B$. Other relevant parameters: $0.03 \le \mathrm{Da}_B \le 300$, $\kappa =10^{-3}$, and $\chi  =1$.}
    \label{fig:flow}
\end{figure}

We next probe the temporal dynamics of the spatially averaged values of the concentrations of the species in Fig.~\ref{fig:flow}. The time is scaled with the gastric emptying timescale $T_G$, as 
\begin{equation}
    t_G = \frac{\tau_\text{adv}}{T_G} t.
\end{equation}
The gastric emptying timescale is the time taken for the stomach to empty half of its contents to the SI. Physically, $2T_G$ (corresponding to $t_G = 2$) is the characteristic digestion interval and provides an estimate for the time the $N\!=\!1$ inlet condition is valid, and can be interpreted as the time it takes to digest incoming food from the inlet by the segment under consideration~\cite{wyatt2021postprandial_t50}. We use $T_G \approx 121$~min~\cite{hellstrom2006physiology,camilleri2012performancet50}. This scaling of the time allows us to probe the transport dynamics over physiologically realistic timescales.

The spatially averaged concentration of nutrients $\langle N \rangle$ and bacteria $\langle B \rangle$ are plotted against $t_G$ in Fig.~\ref{fig:flow}~(a)-(b). The variation is shown over the physiological time window of $0\leq t_G\leq 2$. A logarithmic scale is used to describe $\langle B \rangle$ because of the large range, and the initial condition for bacteria of $\langle B \rangle = 1$ is indicated by a dotted line. The corresponding results for a domain with $\chi=0$, that is, no villi and crypts, are shown by the dashed lines. For all the cases studied, the concentrations approach approximately steady state at longer times $t_G \approx 24$, with quicker convergence for flows that are fast compared to the reaction.

For fast flow speeds relative to the reaction, $\mathrm{Da}_{\text{loc},B} \lesssim 1$, $\mathrm{Da}_{\text{loc},N} \lesssim 1$, the nutrient concentration approaches a steady state value close to the inlet condition $N=1$, while the bacterial concentration diminishes and washes out. This is shown by the yellow and purple curves in Fig.~\ref{fig:flow}~(a)-(b). In this regime, the nutrients penetrate deep into the domain by the fluid flow, while bacteria get cleared out. Absorption by the luminal surface becomes relevant as the nutrient front approaches the crypts and villi. 

This behavior can be interpreted from the timescale plot in Fig.~\ref{fig:timescale}. As nutrients are brought in rapidly from the inlet, their depletion timescale $\tau_N$ increases, while bacterial growth timescale $\tau_B$ decreases. These two timescales become comparable at point (III). Beyond this point, $\tau_N$ increases further with the addition of more nutrients and becomes comparable to the absorption timescale at point (V), while $\tau_B$ decreases and saturates at high concentrations of nutrients. Indeed, in the range $0.8 \lesssim N_\text{scale} \lesssim 1$ in Fig.~\ref{fig:timescale}, the timescale hierarchy is $\tau_\text{adv} < \tau_B < \tau_N \lesssim \tau_\text{abs}$. This implies that advection is the dominant timescale, which brings nutrients from the inlet and washes out bacteria before they can grow. Additionally, nutrients are absorbed by the luminal surface.  

The temporal variation of $\langle B \rangle$ for the case of $U=100 \ \mu$m/s in Fig.~\ref{fig:flow}~(b) is interesting (yellow curve). Since $\tau_B$ is still the second fastest timescale, we note a transient growth in $\langle B \rangle$, following a steep initial decay. This results from a competition between bacterial growth on available nutrients and advective clearance. As the nutrients are brought in rapidly, a significant fraction of bacteria are washed out from the outlet; however, the remaining bacteria in the domain transiently grow on the available nutrients, before they are eventually cleared out, since $\tau_\text{adv} < \tau_B$. For even faster flows, $U=1000 \ \mu$m/s, which yields $\mathrm{Da}_{\text{loc},B} \ll 1$,about 90\% of bacteria in the domain get washed out within $t \approx 0.1 T_G$ (purple curve). Overall, the combination of absorption $\tau_\text{abs}$ and advection timescale $\tau_\text{adv}$ governs the steady state dynamics, when flow speed is fast relative to the reaction. 

For flows slower than reaction, $\mathrm{Da}_{\text{loc},N} \gtrsim 1$ and $\mathrm{Da}_{\text{loc},B} \gtrsim 1$, the variations of $\langle N \rangle$ and $\langle B \rangle$ with $t_G$, are shown by the orange and blue solid curves in Fig.~\ref{fig:flow}~(a)-(b). $\langle B \rangle$ grows significantly and reaches large values in this regime, while $\langle N \rangle$ remains small after an initial transient growth. 

From Fig.~\ref{fig:timescale}, as nutrients are brought in from the $N=1$ inlet, bacterial growth $\tau_B$ fastens, and eventually becomes comparable to the nutrient depletion rate $\tau_N$ in point (III). Bacterial growth stagnates as more nutrients are brought into the domain. Any remaining nutrient brought in from the inlet is then advected out of the system by the flow (for instance, compare the crossover between $\tau_N$ and $\tau_\text{adv}$ for $U=10 \ \mu$m/s at point (IV)). The timescale hierarchy beyond this crossover is $\tau_B < \tau_\text{adv} \lesssim \tau_N$. Absorption does not influence the dynamics because all the nutrients are consumed by bacteria or advected out of the domain. 

A transient growth of $\langle N \rangle$ around $t_G \approx 0.64$ is noted in Fig.~\ref{fig:flow}~(a) (orange and blue curve) corresponding to nutrients supplied from the inlet by the flow before being depleted by bacteria in the domain. Bacterial growth being the dominant mechanism in this regime, yields large concentrations reaching $\langle B \rangle \sim \mathcal{O}(10^3)$ at $t_G=2$. It is interesting to compare the results of $U = 1 \ \mu$m/s (blue) and $U = 10 \ \mu$m/s (orange). We find higher bacterial and nutrient concentration for $U = 10 \ \mu$m/s compared to  $U = 1 \ \mu$m/s, within the physiological time window of $0 \leq t_G \leq 2$. While faster $U$ washes out bacteria, it also increases nutrient availability for the bacteria. This implies the existence of an optimum flow speed $U$ that maximizes nutrient availability and bacterial retention over this physiological interval. 

The long-time approach to the steady-state of $\langle B \rangle$ over a long time $0 \leq t_G \leq 10^3$ is shown in Fig.~\ref{fig:flow}~(c). At long times, the $U=1 \ \mu$m/s attains a larger steady state value than other flow speeds explored. This is expected at long times, since slower speeds result in larger values of Damk\"ohler number for bacteria $\mathrm{Da}_{\text{loc},B} \gg 1$ and $\tau_B \ll \tau_\text{adv}$. Consequently, a larger steady state $\langle B \rangle$ is expected for smaller values of $U$ at long times. A nontrivial result, however, is that intermediate flow speeds optimize nutrient availability in short physiologically relevant timescales $0 \leq t_G \leq 2$. 

The effect of the oscillations in the fluid flow profile is notable for the fastest characteristic flow speed case, for instance, the purple curve in Fig.~\ref{fig:flow}(c). In this regime, the pulsation timescale matches the advective transport $T \sim \tau_\text{adv}$, and influences the species transport. However, for slower flows, where $T \ll \tau_\text{adv}$, the fast oscillations of the flow field get averaged out, and the concentrations respond primarily to the bulk flow.

It is also interesting to note the influence of crypts and villi by comparing with results from a simulation domain without them, shown by dashed curves in Fig.~\ref{fig:flow}. For slower flow speeds compared to reaction, a domain without crypts and villi yields slightly larger $\langle B \rangle$ for $t_G \lesssim 2$ (Fig.~\ref{fig:flow}(b)), although the steady state concentrations are nearly identical at long times (Fig.~\ref{fig:flow}(c)). The transient growth in $\langle N \rangle$ at $t_G \approx 0.64$ is higher for a domain without crypts and villi, while the steady state values remain identical, as shown in Fig.~\ref{fig:flow}(a). This is because the presence of crypts and villi increases the luminal surface area for nutrient absorption, reducing nutrient content in the bulk, and thereby limiting bacterial growth.

The situation reverses in the regime where flow is fast compared to reaction, where the presence of villi and crypts enhances bacterial retention in the physiologically relevant timescale. Although crypts and villi decrease the nutrient content in the bulk by increasing absorption, the larger retention of bacteria is a result of the diffusion-dominated crypts in the domain, which provide a favorable niche for bacterial growth, consistent with prior studies~\cite{wong2023fluid,kim2016quorum}. The crypts thus resist washout of bacteria and promote growth within the boundary layer. For instance, Fig.~\ref{fig:colormap-B-U}(c) shows bacterial accumulation in the boundary layer, in the lower-right region, at $t_G = 2$ (middle panel), and the corresponding $\langle B \rangle$ curves (yellow solid and dashed) in Fig.~\ref{fig:flow}(b). Thus, depending on the flow strength, the intestinal geometry can simultaneously enhance nutrient absorption and promote bacterial retention. 

To quantify bacterial retention, we plot the bacterial load over the digestion interval $\bar{B}_G$ as a function of bacterial Damk\"ohler number in Fig.~\ref{fig:flow}~(d). The quantity $\bar{B}_G$ is defined as the spatiotemporal average of the bacterial concentration over the physiological digestion time window
\begin{equation}
    \bar{B}_G = \frac {1}{2} \int_{t_G=0}^ {t_G=2} \langle B\rangle (t_G) dt_G,
\end{equation}
which we refer to as the bacterial load over the digestion interval. We find that intermediate flow speeds, resulting in $\mathrm{Da}_B \sim \mathcal{O}(1)$, result in maximizing $\bar{B}_G$, and thus enhance bacterial retention.

To summarize this section, we find that fluid flow simultaneously promotes bacterial washout and nutrient availability for bacterial growth, leading to optimal Damk\"ohler numbers, $\mathrm{Da}_B \sim \mathcal{O}(1)$, that maximize bacterial retention. We further find that crypts and villi promote bacterial retention in advection-dominated regimes $\mathrm{Da}_B \lesssim 1$ by providing a sheltering mechanism at the boundary. This effect is negligible for slow flows relative to the reaction, where the enhanced surface area leads to more nutrient absorption and lesser nutrient availability in the bulk, which moderately decreases bacterial concentrations.
\subsection{The effect of varying the nutrient-bacteria coupling ratio $\kappa$}
We next explore the effect of varying the nutrient-bacteria coupling ratio $\kappa$, on bacterial and nutrient dynamics in the SI. We hypothesize that, in the presence of fluid flow, bacterial growth is modulated by nutrient quantity $N_0$, nutrient conversion efficiency $\gamma_B/\gamma_N$, and initial bacterial load $B_0$, which influence the timescales $\tau_B$, $\tau_N$, and $\tau_\text{abs}$.
As shown in Eq.~\eqref{eq:kappa}, $\kappa$ quantifies the competition between nutrient depletion and bacterial growth, and is highly dependent on nutrient availability $N_0$, efficiency of nutrient conversion or nutrient quality, $\gamma_B/\gamma_N$, and initial bacterial concentration $B_0$. A smaller value of $\kappa$ favors bacterial growth, since bacteria can grow rapidly even when the nutrient depletion is slow. Thus $\kappa$ can be modulated by both the nutrient quantity and the quality of conversion, as well as the initial bacterial concentration in the SI, which can vary depending on the SI location~\cite{hayashi2005molecular,kastl2020structure}. Additionally, pathological conditions and diet may, in principle, alter nutrient availability and bacterial load, thereby modifying $\kappa$~\cite{donaldson2016gut,saffouri2019small,frost2019impaired, camilleri2018gastroparesis_kappa, cleminson2025gut}.
\begin{figure}[h!]
    \centering

    \includegraphics[width=1.0\linewidth]{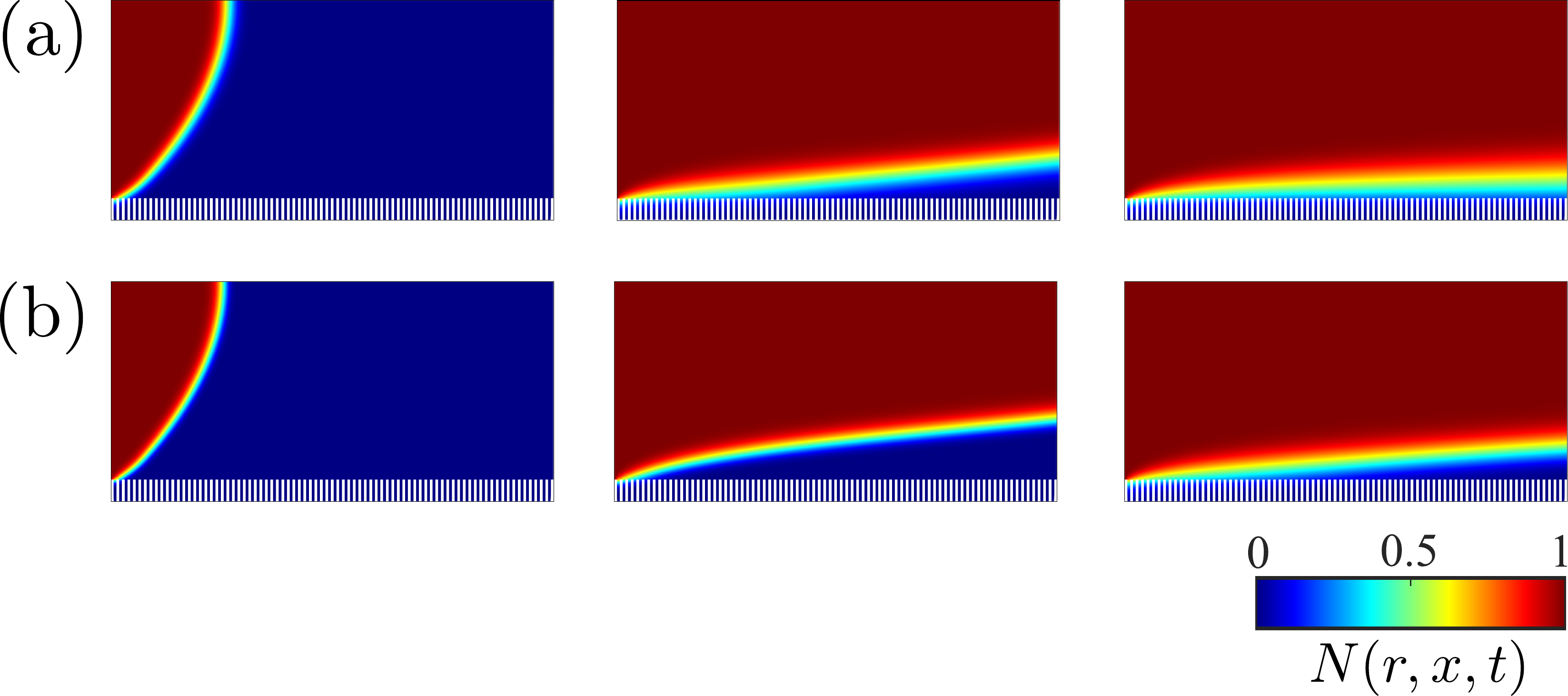}
    \caption{Color contours of $N(r,x,t)$ shown at two values of the nutrient-bacteria coupling ratio, (a) $\kappa= 2.36 \times 10^{-6}$, and (b) $\kappa = 10$. Time increases from left to right, with three instances shown at $t_G =0.01 $, $t_G = 0.1$, and $t_G = 1$. Other relevant parameters: $\chi=1$, $U = 100\ \mu$m/s, and $\text{Da}_B = 0.3$.}
    \label{fig:kappa_N}
\end{figure}

Numerically, we vary $\kappa$ by fixing the global Damk\"ohler number for bacteria between $0.03 \leq \text{Da}_B \leq 30$, corresponding to a variation in characteristic flow speed between $1 \ \mu \text{m/s} \leq U \leq 1000 \ \mu \text{m/s}$. We then vary the global Damk\"ohler number for nutrient $\text{Da}_N$, which changes $\kappa = \text{Da}_N/\text{Da}_B$ for a given flow field. The approach is reasonable, since we fix $\gamma_B$ to represent the growth rate of E. coli, and vary $\gamma_N$, $N_0$, and $B_0$ according to Eq.~\eqref{eq:kappa}. 

We show the spatiotemporal evolution of nutrients using color contours of $N(r,x,t)$ in Fig.~\ref{fig:kappa_N}, for small and large values of $\kappa$ in panels (a) and (b), respectively, for $U=100 \ \mu$m/s. Since the characteristic flow speed is fast compared to the reaction, the nutrient profile is stretched out and penetrates fully into the domain, including the crypt region. While the two cases are broadly similar, large values of $\kappa$ lead to smaller nutrient concentrations in the bulk, noticeable by the larger depleted spatial region (blue) in the middle and the rightmost panels at $t_G=0.1$ and $t_G=1$, respectively. This is because a large $\kappa$ suppresses bacterial growth, which in turn promotes nutrient absorption. A larger nutrient-depleted spatial zone near the crypts and villi is formed, where nutrients are absorbed by the luminal surface, leaving fewer nutrients in the bulk, indicated by blue in Fig.~\ref{fig:kappa_N}(b). 
\begin{figure}[h!]
    \centering

    \includegraphics[width=1.0\linewidth]{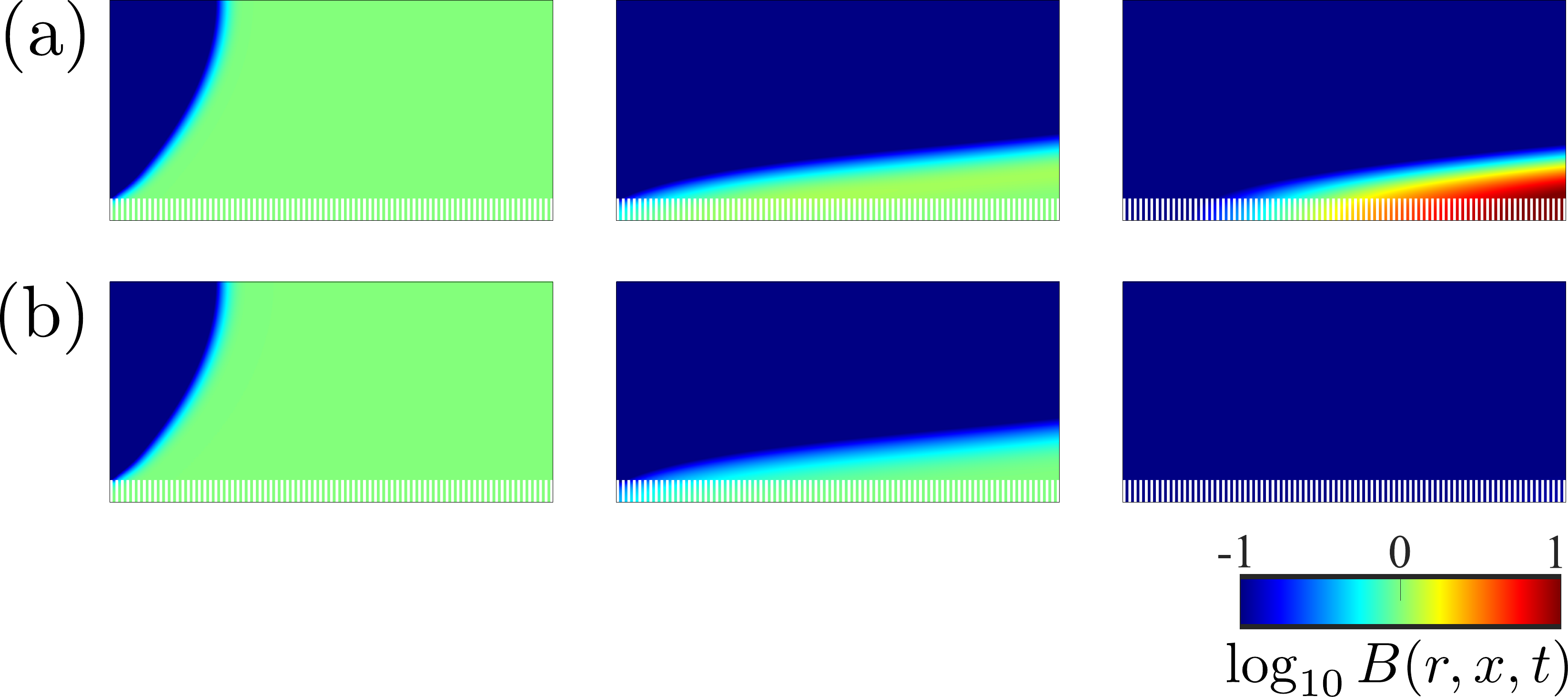}
    
    \caption{Color contours of $\log_{10} B(r,x,t)$ shown at two values of the nutrient-bacteria coupling ratio, (a) $\kappa= 2.36 \times 10^{-6}$, and (b) $\kappa = 10$. Time increases from left to right, with three instances shown at $t_G =0.01 $, $t_G =0.1$, and $t_G = 1$. Other relevant parameters: $\chi=1$, $U = 100\ \mu$m/s, and $\text{Da}_B = 0.3$.}
    \label{fig:kappa_B}
\end{figure}
The corresponding spatiotemporal evolution of bacterial concentration is shown in Fig.~\ref{fig:kappa_B}, for a small and a large value of $\kappa$, using color contours of $\log_{10} B(r,x,t)$. We find that the smaller values of $\kappa$ lead to overgrowth of bacteria relative to the initial condition of $\langle B \rangle \approx 1$, as shown in Fig.~\ref{fig:kappa_B}(a) and larger values of $\kappa$ lead to washout as shown in Fig.~\ref{fig:kappa_B}(b). Additionally, for $U=100 \ \mu$m/s, which is fast compared to growth $\mathrm{Da}_{\text{loc},B} < 1$, we find the growth to be localized near the crypt and villi region, as expected. 

\begin{figure}[h!]
    \centering
    
    \includegraphics[width=1.0\linewidth]{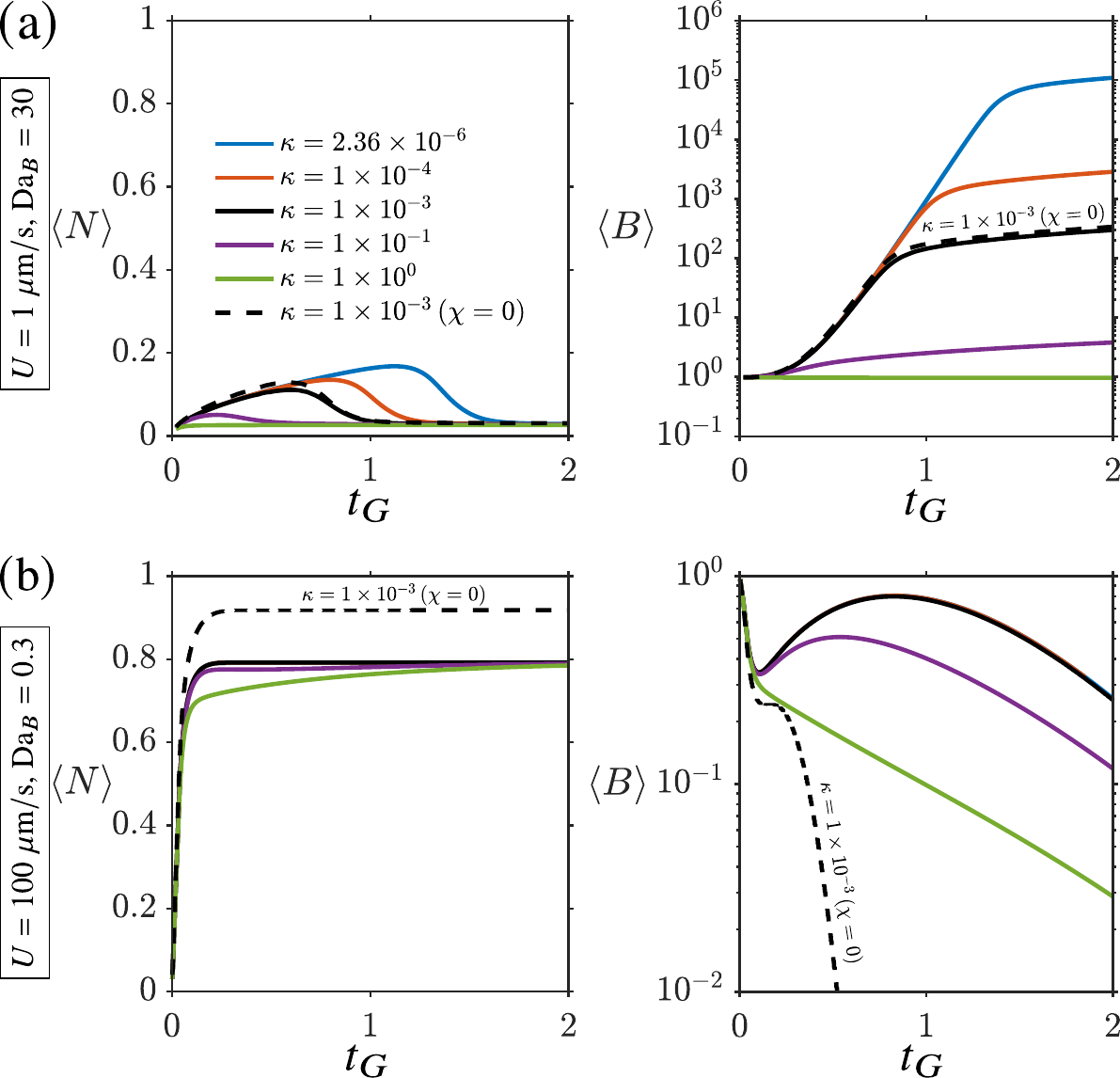}
    \caption{The temporal variations of the spatially averaged nutrient $\langle N \rangle$ and bacterial concentration $\langle B \rangle$ under different values of $\kappa$. (a) $\langle N \rangle$ and $\langle B \rangle$ at $U\!\! =\!\! 1\ \mu$m/s.(b) $\langle N \rangle$ and $\langle B \rangle$ at $U\!\! =\!\! 100\ \mu$m/s. Other relevant parameters: $\chi=1$, and $\mathrm{Da}_B =30$ for $U=1\ \!\mu$m/s and $\mathrm{Da}_B =0.3$ for $U=100\ \!\mu$m/s. The dashed curves correspond to results in the domain without villi and crypts ($\chi = 0$) for $\kappa=1 \times 10^{-3}$.}
    \label{fig:kappa}
\end{figure}

Figure~\ref{fig:kappa} shows the temporal variation of $\langle N \rangle$ and $\langle B \rangle$ for different values of $\kappa$ during the physiological time window or the digestion interval $0 \leq t_G \leq 2$. Two characteristic flow speeds are considered: slower flow speed compared to reaction, $U = 1 \ \mu$m/s in Fig.~\ref{fig:kappa}(a), and the case of faster flow speed relative to reaction $U = 100 \ \mu$m/s in Fig.~\ref{fig:kappa}(b). For the case of $\kappa = 10^{-3}$, the results corresponding to a domain without crypts and villi $\chi=0$ are shown using a dashed line, for comparison. We vary $\kappa$ within a physiologically realistic range of $2.36 \times 10^{-6} \leq \kappa \leq 1$, where the lower and upper bounds are obtained from Ref.~\cite{codutti2022changing} and Ref.~\cite{cremer2016effect}, respectively.

For slow flow speed compared to the reaction,  irrespective of $\kappa$, the variation of $\langle N \rangle (t_G)$ approaches a comparable value at $t_G=2$ largely independent of $\kappa$, as shown in the left panel of Fig.~\ref{fig:kappa}(a). For larger values of $\kappa$, the average value of $\langle N \rangle$ over the digestion interval is slightly smaller. The corresponding results of the variation of $\langle B \rangle(t_G)$ show that smaller values of $\kappa$ aid in bacterial overgrowth. Indeed, for the smallest value studied, $\kappa = 2.36 \times 10^{-6}$, bacteria overshoot to a value of $\langle B \rangle \approx 10^5$ at $t_G=2$.
It is interesting to interpret and contextualize these observations with the timescale analysis in Fig.~\ref{fig:timescale}. 

For $\mathrm{Da}_{\text{loc},N} \gg 1$ and $\mathrm{Da}_{\text{loc},B} \gg 1$, corresponding to slow flow speed relative to the reaction, both nutrient depletion and bacterial growth dominate advective transport, $\tau_\text{adv} \gg \tau_B, \tau_N$. As a result, the dynamics is reaction dominated, and any nutrient brought in from the inlet is immediately depleted to produce bacterial biomass. The growth and depletion timescales become comparable at point (III) in Fig.~\ref{fig:timescale}, which sets the steady state dynamics. Using the steady state constraint Eq.~\eqref{eq:n+kappa_b}, $N \sim 1 - \kappa B$, implying a weak dependence of nutrient concentration on $\kappa$, with larger $\kappa$ yielding slightly smaller $\langle N \rangle$. The corresponding bacterial concentration at steady state scales as $B \sim \frac{1-N}{\kappa}$, yielding a strong inverse dependence $B\sim 1/\kappa$. This explains the observed overshoot in $\langle B \rangle$ for smaller values of $\kappa$, as shown in the right panel of Fig.~\ref{fig:kappa}(a). Indeed, as $\kappa \to 0$, the bacterial depletion term in the nutrient conservation equation Eq.~\eqref{eq:nutrients} vanishes, which implies nutrients are a passive scalar available for bacterial growth without any bacteria-mediated depletion.

For fast flow speeds relative to the reaction, the variation of $\langle N \rangle (t_G)$ and $\langle B \rangle (t_G)$ is nontrivial, as shown in Fig.~\ref{fig:kappa}(b). As before, larger values of $\kappa$ yield smaller $\langle N \rangle$ on average. The effect of $\kappa$ variation on $\langle B \rangle(t)$ is interesting to note. As expected, smaller values of $\kappa$ lead to larger values of $\langle B \rangle(t)$. This trend holds till a threshold, after which reducing $\kappa$ does not have any effect on bacterial growth. In our results, all the curves of $\langle B \rangle$ variation collapse for $\kappa \lesssim 10^{-3}$.

Since $\mathrm{Da}_{\text{loc},N} \ll 1$ and $\mathrm{Da}_{\text{loc},B} \ll 1$ for fast flow speeds relative to reaction, advective transport dominates. As a result, nutrients are rapidly supplied from the inlet, resulting in increasing $\tau_N$ beyond point (III) in Fig.~\ref{fig:timescale}. Absorption enters the dynamics at sufficiently high nutrient concentration (point V in Fig.~\ref{fig:timescale}). From Eq.~\eqref{eq:timescale-N}, $\tau_N \sim 1/\kappa$, which implies smaller values of $\kappa$ lead to faster approach of $\tau_N$ to point (V) in Fig.~\ref{fig:timescale}, which is the absorption-limited regime. This leads to a saturation in bacterial growth beyond a certain value of $\kappa$ such that any further reduction in $\kappa$ does not aid in bacterial growth, as shown in Fig.~\ref{fig:kappa}(b). 

It is interesting to compare results from a domain with $\chi=0$. The case of $\kappa=10^{-3}$ for $\chi=0$ is shown by the black dashed curves in Fig.~\ref{fig:kappa}. For slow flow speed relative to reaction, both $\langle N \rangle$ and $\langle B \rangle$, on average, increase, as shown in Fig.~\ref{fig:kappa}(a), and are larger than the corresponding results with $\chi = 1$. For faster flows compared to reaction, while $\langle N \rangle$ increases slightly on average, $\langle B \rangle$ washes out within $t_G\approx0.5$ for $\chi=0$. In this regime, the presence of crypts and villi enhances bacterial retention. Since the absence of crypts and villi decreases the luminal surface area for nutrient absorption, it results in higher nutrient availability in the bulk. For slower flow speeds, this availability may increase $\langle B\rangle$. For faster flows, the combination of crypt-induced bacterial retention and small $\kappa$ values enables bacterial retention over physiologically relevant timescales.
\begin{figure}[h!]
    \centering

    \includegraphics[width=0.8\linewidth]{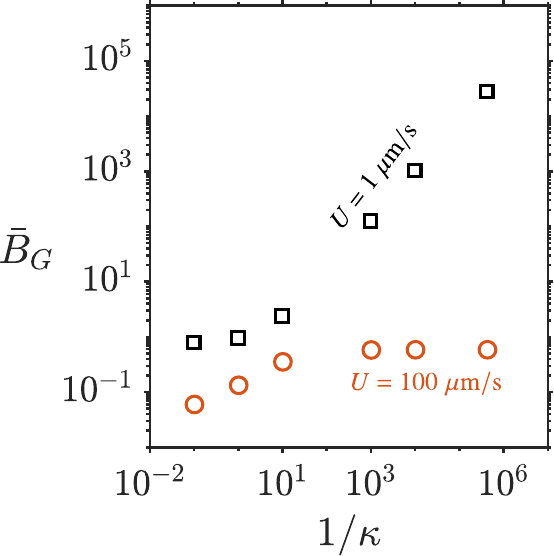}
    \caption{Bacterial load over the digestion interval ${\bar{B}_G}$ plotted against $1/ \kappa$ for two flow speeds; $U=1\ \!\mu$m/s with black squares and $U =100 \ \!\mu$m/s with orange circles. The Y-axis is plotted on a logarithmic scale. Other relevant parameters: $\chi=1$, $  2.36 \times 10^{-6} \leq\kappa \leq 10$, and $\mathrm{Da}_B =30$ for $U=1\ \!\mu$m/s and $\mathrm{Da}_B =0.3$ for $U=100\ \!\mu$m/s.}
    \label{fig:kappa_opt}
\end{figure}

 We next show the variation of $\bar{B}_G$ with $\frac{1}{\kappa}$ in Fig.~\ref{fig:kappa_opt}. For slow flow speeds compared to reaction, the steady-state expectation is $\bar{B}_G \sim \frac{1}{\kappa}$, which is shown by the overshoot by black squares. In the regime where flow is fast compared to reaction, the absorption-limited dynamics lead to a saturation in the average bacterial concentration over the digestion interval, as shown by the orange circles.
 
 To summarize, we find that bacterial concentrations scale as $\sim 1/\kappa$ when the flow is slow compared to the reaction, $\mathrm{Da}_B \gtrsim 1$, and the bacteria consume the incoming nutrients before they reach the luminal surface. This results in bacterial concentration shooting up for $\kappa \ll 1$. For $\mathrm{Da}_B \lesssim 1$, as $\kappa$ below $\kappa \sim \mathcal{O}(10^{-3})$, the bacterial load plateaus upon further lowering of $\kappa$. This is because in this advection-dominated regime, nutrients reach the luminal surface and the dynamics become absorption-limited.

\subsection{The effect of nutrient-dependent absorption}
\label{sec:nutrient-absorb}
Since absorption-limitation is an important factor for bacterial retention, we now examine how variation in the host-mediated absorption kinetics affects bacterial dynamics. We hypothesize that the nutrient-uptake kinetics can alter bacterial growth by altering the nutrient absorption timescale $\tau_{\text{abs},N}$. In our analysis so far, we have implemented Eq.~\eqref{eq:abs1} to model host-mediated absorption flux, where the absorption rate is $\beta$, and the kinetics is first order with respect to nutrient concentration. In this case, $\beta$ is independent of the nutrient concentration, and the associated absorption timescale is constant, $\tau_\text{abs} = \tau_\text{adv}/\beta = R/\lambda$, and is shown by the horizontal green dashed line in Fig.~\ref{fig:timescale}.
\begin{figure}[h!]
    \centering

    \includegraphics[width=1.0\linewidth]{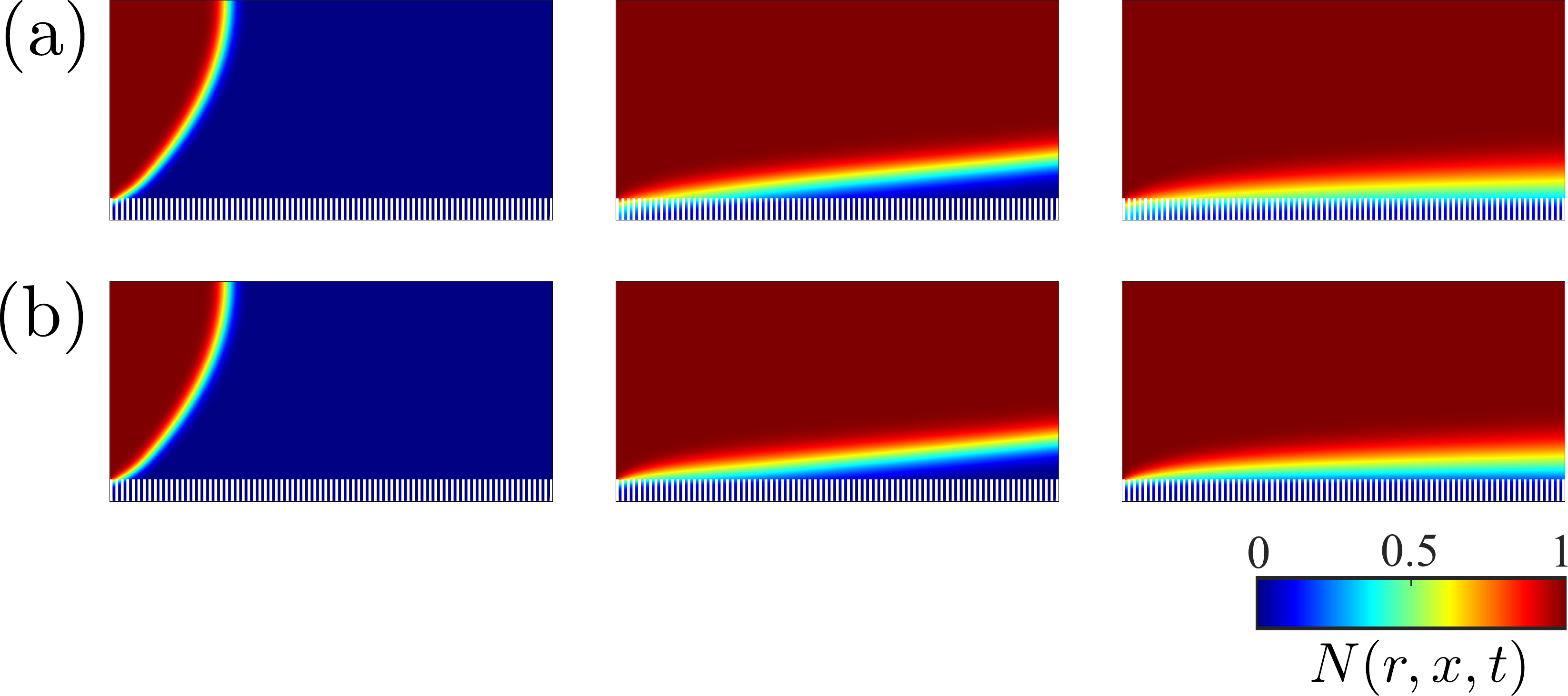}
    \caption{Color contours of $N(r,x,t)$ for $t_G \approx 0.01$, $ 0.1$ and $1$ (left to right) for absorption kinetics given by (a) Eq.~\eqref{eq:abs2} (b) Eq.~\eqref{eq:abs1}. Other relevant parameters: $\kappa = 2.36 \times 10^{-6}$, $\lambda = 1\times 10^{-6}$m/s, $U\!=\!100\ \! \mu$m/s, and $\mathrm{Da}_B =0.3$ }
    \label{fig:nonlinearrobin_field_n}
\end{figure}

While Eq.~\eqref{eq:abs1} has been used in past numerical models~\cite{codutti2022changing,ishikawa2011transport}, we explore a physically realistic absorption model, where the rate depends nonlinearly on $N$, given by Eq.~\eqref{eq:abs2}. The justification behind this choice is that the host absorption cannot increase indefinitely with the nutrient concentration~\cite{gorboulev2012na_ABR_N_DEPENDENT}. Specifically, we use a {Michaelis--Menten}-type uptake kinetics in Eq.~\eqref{eq:abs2}~\cite{taghipoor2012mathematical,meddings1989intestinal_nonlinearrobin, michaelis1913kinetik}, for which the absorption flux saturates for $N \gg N_\text{abs}$, and reduced to Eq.~\eqref{eq:abs1} for $N \ll N_\text{abs}$. We have used $N_\text{abs}=0.1$, which implies that the nutrient-dependent dynamics become important at 10\% of the incoming nutrient concentration from the inlet. The resulting nonlinear absorption rate yields a concentration-dependent timescale $\tau_{\text{abs},N}$ that is given by Eq.~\eqref{eq:t_absN} and shown by the green solid curve in Fig.~\ref{fig:timescale}.

\begin{figure}[h!]
    \centering
    
    \includegraphics[width=1.0\linewidth]{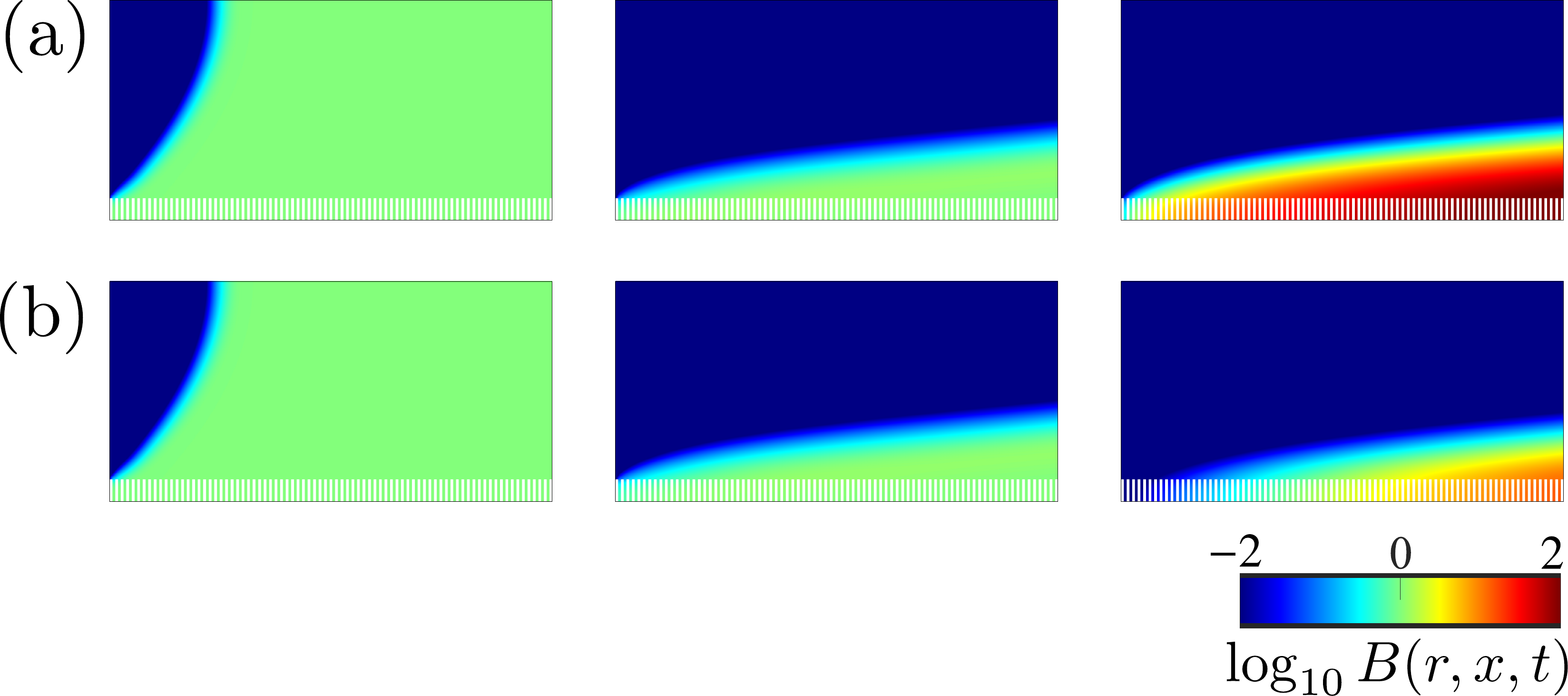}
    \caption{Color contours of $\log_{10} B(r,x,t)$ $t_G \approx 0.01$, $ 0.1$ and $1$ (left to right) for absorption kinetics given by (a) Eq.~\eqref{eq:abs2}  (b) Eq.~\eqref{eq:abs1}. Other relevant parameters: $\kappa = 2.36 \times 10^{-6}$, $\lambda = 1\times 10^{-6}$m/s, $U\!=\!100\ \!\mu$m/s, and $\mathrm{Da}_B =0.3$ }
    \label{fig:nonlinearrobin_field_b}
\end{figure}

The color contours of $N(r,x,t)$ are shown in Fig.~\ref{fig:nonlinearrobin_field_n}, for a characteristic flow speed $U = 100\ \mu\text{m/s}$, corresponding to a flow-dominated regime. The nutrient fields appear qualitatively similar, indicating that the nonlinear dependence of the absorption flux on nutrient concentration does not significantly alter the bulk nutrient dynamics. The corresponding color contours of $\log_{10} B(r,x,t)$ are shown in Fig.~\ref{fig:nonlinearrobin_field_b}. The nutrient-dependent absorption kinetics, in this case, lead to significantly enhanced bacterial growth compared to the nutrient-independent case. This is expected, as a concentration-dependent absorption model leaves more nutrients available in the bulk, which are subsequently consumed by the growing bacteria.

\begin{figure}[h!]
    \centering

    \vspace{0.4cm}
    
    \includegraphics[width=1.0\linewidth]{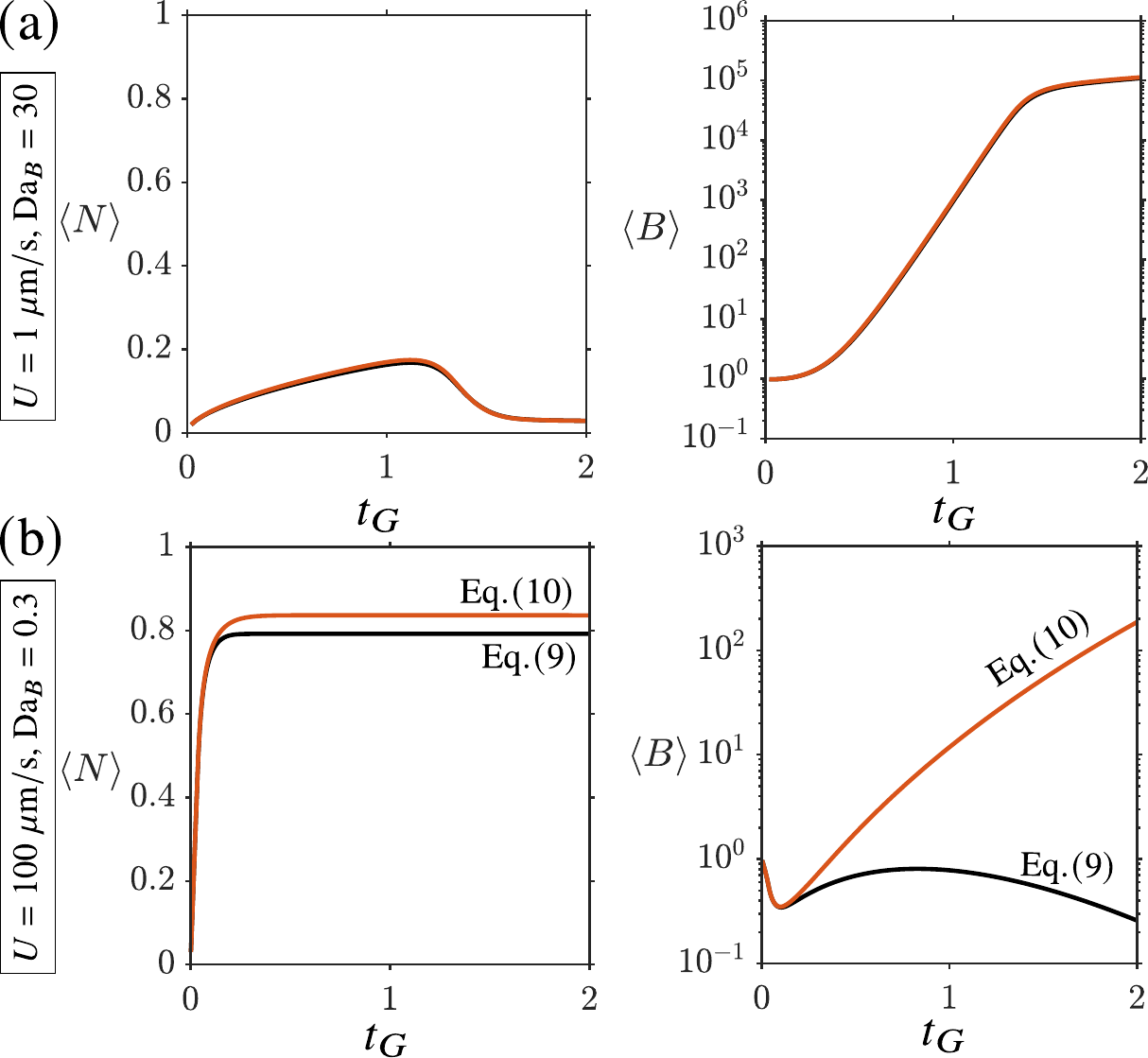}
    \caption{Variation of $\langle N \rangle$ and $\langle B \rangle$ with scaled time for nutrient-dependent and nutrient-independent absorption scenarios. (a) $U=1\ \mu$m/s (b) $U=100 \ \mu$m/s. Other relevant parameters: $\kappa = 2.36 \times 10^{-6}$, $\lambda = 1\times 10^{-6}$m/s, and $\mathrm{Da}_B =30$ for (a) and $\mathrm{Da}_B =0.3$ for (b).}
    \label{fig:robin}
\end{figure}

We next explore the nutrient-dependent and nutrient-independent absorption scenarios by plotting the variation of $\langle N \rangle$ and  $\langle B \rangle$ in Fig.~\ref{fig:robin}. When the flow is slow compared to the reaction $\mathrm{Da}_{\text{loc},N} \gg 1$, the nutrient concentration gets depleted by bacteria before it can reach the luminal surface for absorption. As a result, changing the absorption model does not have a significant effect on $\langle N \rangle$ and  $\langle B \rangle$. This is shown in Fig.~\ref{fig:robin}(a) for $U=1 \ \mu$m/s.

For faster flows compared to the reaction, the dynamics are absorption-limited as discussed earlier.
This scenario is shown by Fig.~\ref{fig:robin}(b). In this regime, nutrient-dependent absorption results in more nutrients in the bulk, leading to bacterial overgrowth. This is because at high nutrient concentrations, the nutrient-dependent absorption timescale becomes large compared to the other transport timescales, shown by the solid green curve in Fig.~\ref{fig:timescale}.
This leads to more nutrients available in the domain, which are consumed to produce bacterial biomass. Indeed, even when $\mathrm{Da}_{\text{loc},B} \ll 1$, we find bacterial overgrowth as shown in the right panel of Fig.~\ref{fig:robin}(b).

In summary, a nutrient-dependent absorption rate that saturates at high nutrient concentrations promotes bacterial retention when $\mathrm{Da}_B \lesssim 1$, by increasing the nutrient availability in the bulk. For $\mathrm{Da}_B \gtrsim 1$, this has no effect since the nutrients do not reach the luminal surface for absorption, and absorption kinetics do not enter the dynamics.

\subsection{The effect of variations in $\chi$}
\label{sec:chi-bacteria}
We next explore the effect of crypt spacing and its influence on bacterial retention. We hypothesize that $\chi$ alters bacterial growth by modifying the retention provided by the diffusion-dominated region near the wall and by altering the surface area for nutrient absorption. As discussed in the preceding sections, the presence of crypts favors bacterial retention when the flow is relatively fast compared to the growth rate, $\mathrm{Da}_B \ll 1$. We define a geometric factor related to the ratio of crypt width to villus width $\chi$ in Eq.~\eqref{eq:chi}. In our results thus far, we have used $\chi=1$~\cite{kiela2016physiologyvilli}, corresponding to equal villus and crypt width $w_c = w_v$, and compared that with a domain without villi and crypt, that is, $\chi=0$. 
\begin{figure}[h!]
    \centering

    \includegraphics[width=1.0\linewidth]{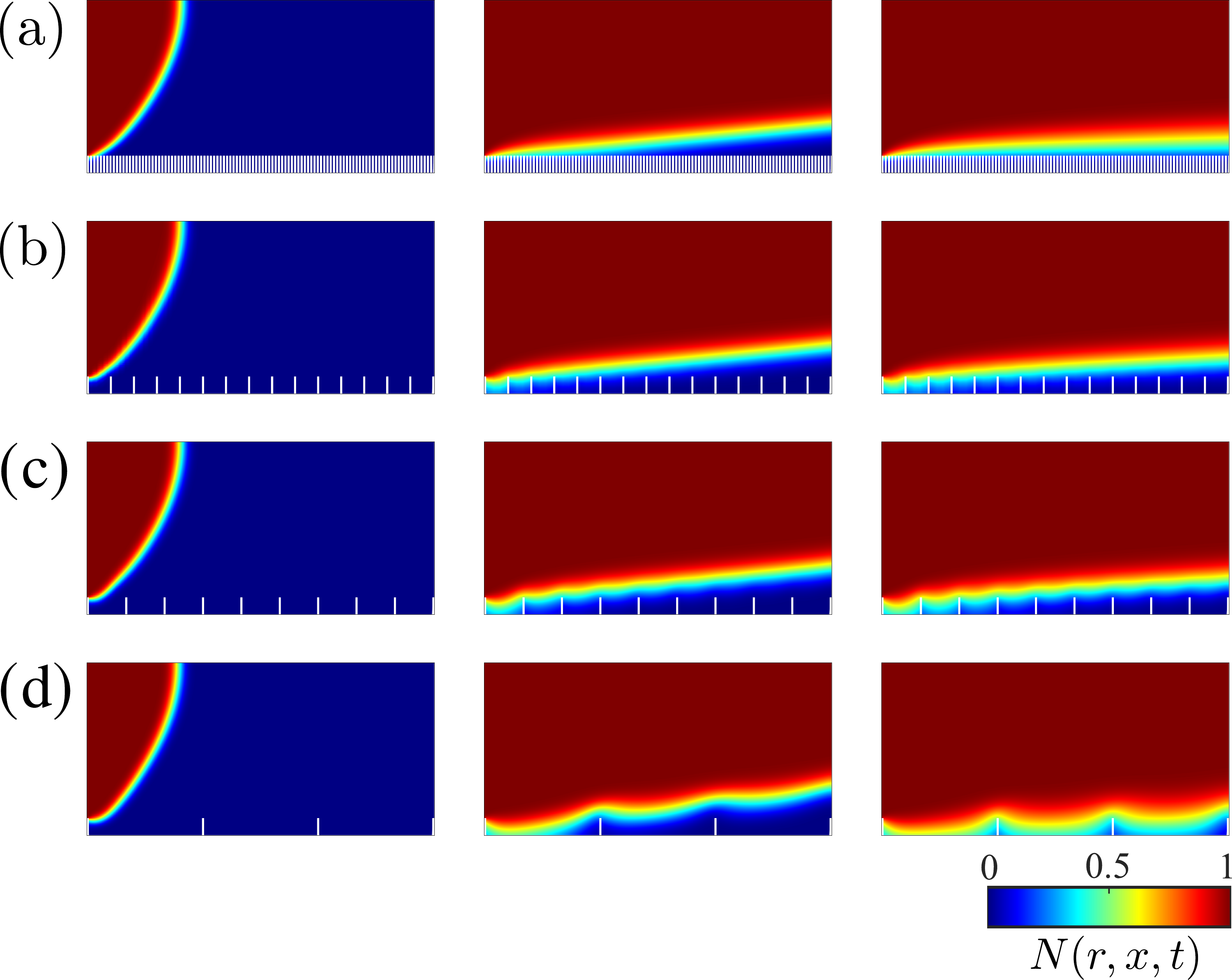}
    \caption{Color contours of $N(r,x,t)$ in a simulations domain with  (a) $\chi\!=\!1 $, (b)$ \chi\! =\!9.7$ and, (c) $\chi \!=\!52.4$, (d) $\chi\! = \!159$, at $t_G=0.01$, $0.1$ and $1$ (left to right). Other relevant parameters: $U=100 \ \! \mu$m/s, $\kappa = 1 \times 10^{-3}$, and $\mathrm{Da}_B =0.3$}
    \label{fig:chi_field_N}
\end{figure}

We now ask how the arrangement of the luminal geometry affects the nutrient-bacterial system. This is motivated by pathological conditions, including Crohn's disease~\cite{torres2017crohn}, celiac disease~\cite{caio2019celiac}, tropical sprue~\cite{brown2014tropical}, and enteropathy~\cite{gentile2012autoimmune}, which can alter the villi-crypt morphology. We explore this by varying the geometric factor $\chi$. Numerically, this is implemented by changing our simulation domain by keeping the villus width constant $w_v$, and varying the crypt spacing $w_c$. We examine the range of $0\le \chi \le 159$. The lower bound of  $\chi=0$ corresponds to a domain where the villi merge, resulting in a continuous surface with a bulk radius of $0.9$. The upper bound corresponds to a domain with {two villi, at either ends, and no villi in the rest of the domain, resulting in $w_c = (\Gamma R - 2w_v)$ and $\chi = (2R - w_v)/w_v$}, where  $w_v = 1.25 \times 10^{-2}R$~\cite{lim2015flow,moog1981lining}, yielding  $\chi=159$.

We plot the color contours of the nutrient concentration field $N(r,x,t)$ for four cases with increasing $\chi$ in Fig~\ref{fig:chi_field_N}. Since $\chi$ controls the density of villi in the domain, its variation inherently changes the total surface available for nutrient absorption. Figure~\ref{fig:chi_field_N} indicates that while the nutrient concentration in the bulk of the domain is qualitatively similar, significant differences arise in the region of $r \gtrsim 0.9$. Larger values of $\chi$ enhance nutrient penetration and allow the nutrient front to reach the surface at $r=1$, while smaller values of $\chi$, in general, restrict the front from reaching $r=1$. It is theoretically expected that in the limit of $\chi \to 0$, where the villi merge to form a continuous surface, the behavior should qualitatively recover the same behavior as $\chi \gg 1$.

\begin{figure}[h!]
    \centering

    \includegraphics[width=1.0\linewidth]{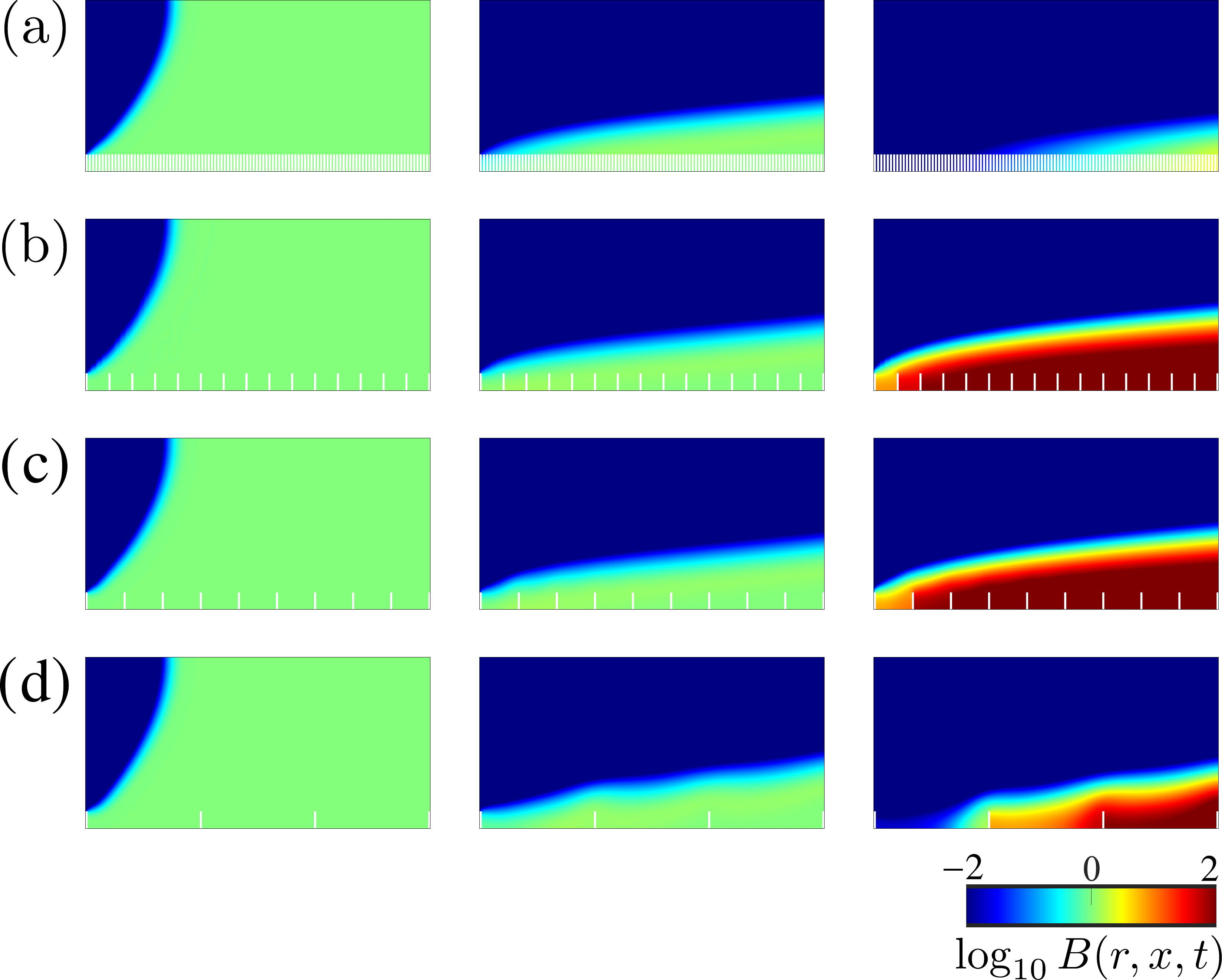}
    \caption{Color contours of $\log_{10} B (r,x,t)$ for (a) $\chi\!=\!1 $, (b)$ \chi\! =\!9.7$ and, (c) $\chi \!=\!52.4$, (d) $\chi\! = \!159$ at $t_G=0.01$, $0.1$ and $1$ (left to right). Other relevant parameters: $U=100 \ \! \mu$m/s, $\kappa = 1 \times 10^{-3}$, and $\mathrm{Da}_B =0.3$ }
    \label{fig:chi_field_B}
\end{figure}

We next plot the corresponding color contours of $\log_{10} B(r,x,t)$ in Fig~\ref{fig:chi_field_B}. As discussed in the prior section, when advection is faster than the growth rate $\tau_{B} > \tau_{adv}$, crypts delay the eventual washout of bacteria and aid in bacterial retention in physiologically relevant timescales. This is because altering $\chi$ changes the diffusion-dominated zone, which favors bacterial retention. With larger values of $\chi$, bacterial retention enhances, up to a threshold, beyond which increasing $\chi$ reduces retention. This behavior is illustrated in Fig.~\ref{fig:chi_field_B} for different values of $\chi$, where the bacterial concentration increases as $\chi$ is varied from $\chi = 1$ to $\chi = 16.8$, and decreases with further increase in $\chi$.

\begin{figure}[h!]
    \centering
 
    \includegraphics[width=1.0\linewidth]{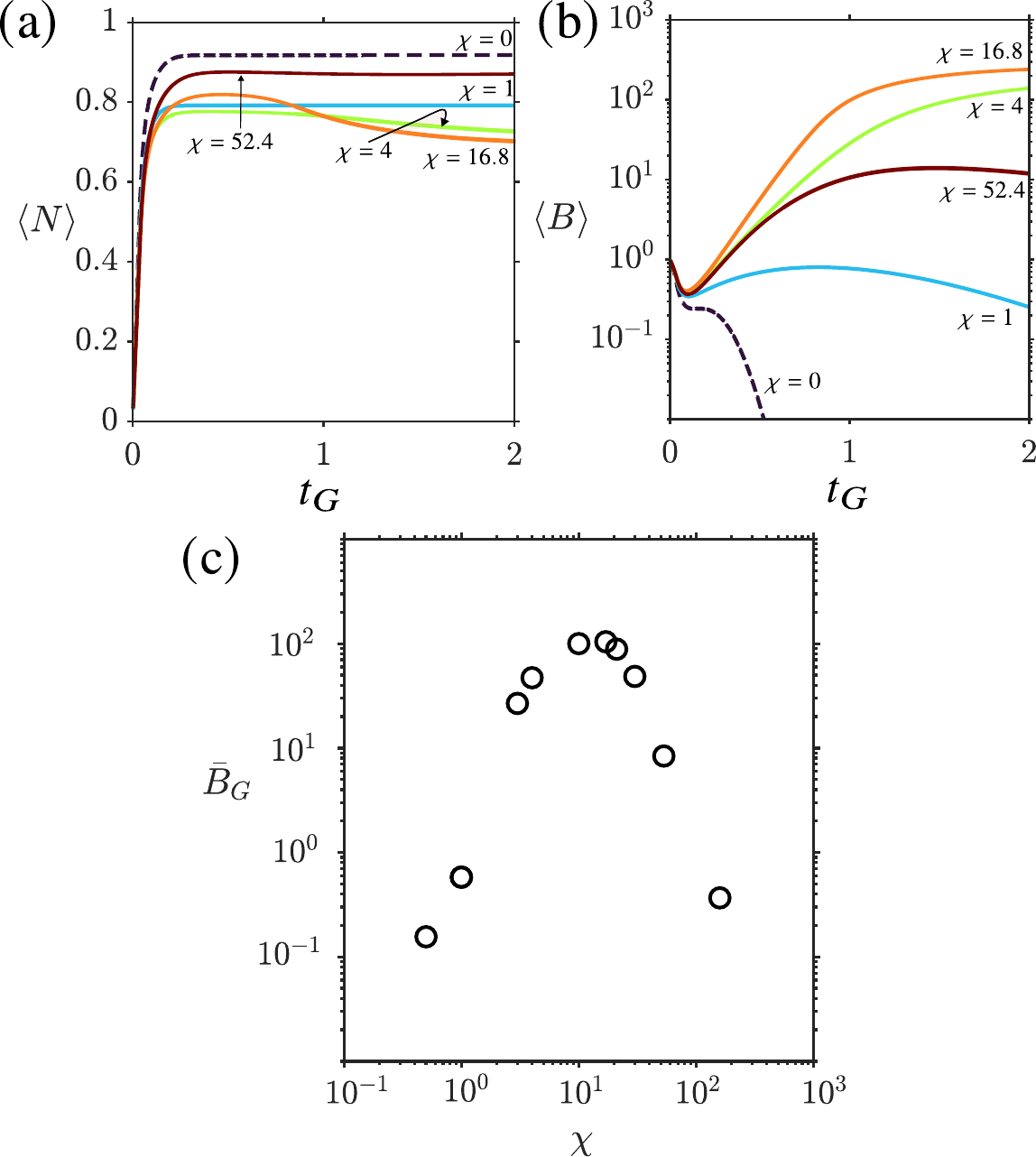}
    \caption{The temporal variation of $\langle N \rangle$ and $\langle B \rangle$ for different values of $\chi$, indicated (a) $\langle N \rangle$ as a function of $t_G$. (b) $\langle B \rangle$ as a function of $t_G$, with the Y-axis logarithmic. (c) $\bar{B}_G$ as a function of $\chi$, plotted on logarithmic axes. Relevant simulation parameters: $U=100 \ \! \mu$m/s, $\kappa = 1 \times 10^{-3}$, and $\mathrm{Da}_B =0.3$ }
    \label{fig:chi}
\end{figure}

We next plot the temporal variation of $\langle N \rangle$ and $\langle B \rangle$ for different values of $\chi$ in Fig.~\ref{fig:chi}(a)-(b), over the digestion time interval. Increasing $\chi$ reduces $\langle N \rangle(t_G)$ and enhances $\langle B \rangle(t_G)$, until a limit, beyond which there is a reversal in the trend. 

Figure~\ref{fig:chi}(c) plots the bacterial load over the digestion interval $\bar{B}_G$ as a function of $\chi$. The alteration of $\chi$ affects the bacterial retention by two competing mechanisms: (1) It modifies the diffusion-dominated space that favors bacterial growth, and (2) alters the surface area for nutrient absorption, which changes nutrient availability in the bulk for bacterial growth. Low values of $\chi$, while favoring the diffusion-dominated bacterial niche development, reduce the available nutrients in the bulk for bacterial growth. Similarly, higher values of $\chi$ reduce the diffusion-dominated bacterial niche but generate more nutrients in the bulk for bacterial growth. We find that an intermediate value of $\chi \sim 10$ maximizes bacterial retention within the physiological time window. It is interesting to note that experimental studies have reported values of $\chi$ to be in a similar range, suggesting that the SI lining may be organized in a manner that favors bacterial retention~\cite{winne1989effect_villosity,moog1981lining,lim2015flow}.
To summarize this section, we find that increasing $\chi$ generates more nutrients in the bulk but reduces the diffusion-dominated space that shelter bacteria against washout. This yields an optimal intermediate crypt spacing that maximizes bacterial retention.

\section{Discussion and Conclusions}\label{sec:conclusions}

We have used high-order numerical simulations to quantify bacterial retention in a segment of the SI under physiologically realistic conditions, using a 2D-axisymmetric domain representing an idealized SI segment. We have studied a broad range of conditions that are of physiological interest, including the effect of flow speeds, nutrient quality and quantity, nutrient absorption, and inner-lining morphology of the SI. We have presented a careful study that builds in complexity, starting from framing a physiologically realistic reaction-advection-diffusion model coupling nutrients and bacteria, developing a timescale framework to identify dominant transport mechanisms, and solving the model under different conditions of flow, reaction, absorption, and geometry. 

Our intention was to choose physiologically relevant parameter regimes to gain physical insights into the complex nutrient-bacterial dynamics. Our approach has allowed us to probe the complex dynamics of bacterial retention in the SI, where many fundamental questions remain, and at a level of qualitative detail that is currently not possible experimentally. We have shown that bacterial retention over physiologically realistic timescales depends significantly on the flow and reaction conditions. We quantify bacterial retention using the spatiotemporally averaged bacterial concentration over the digestion interval, $\bar{B}_G$.

We find that fluid flow simultaneously washes out bacteria and supplies nutrients to the SI, which leads to an optimal Damk\"ohler numbers, $\mathrm{Da}_B \sim \mathcal{O}(1)$, which optimizes bacterial retention. Bacterial concentrations overshoot when $\mathrm{Da}_B \gg 1$, and nutrients are depleted before reaching the luminal wall for absorption. In this regime, both the bacterial growth and nutrient depletion timescales are small compared to the advection timescale.

Bacterial retention is reduced when $\mathrm{Da}_B \ll 1$, as bacteria get washed out from the domain, and nutrient availability in the bulk diminishes due to absorption by the luminal surface. Retention in this flow-dominated, washout regime improves for smaller values of $\kappa$, which quantifies the ratio of nutrient depletion rate to bacterial growth rate and depends on nutrient quantity, conversion efficiency, and available bacterial load in the domain. We find that bacterial retention scales inversely with $\kappa$, $\bar{B}_G \sim 1/\kappa$ overall, up to a limit of $\kappa \sim \mathcal{O}(10^{-3})$, beyond which decreasing $\kappa$ does not result in any improvement and the dynamics is absorption-limited.

With absorption-limitation being a crucial factor in bacterial dynamics, we also explore the details of the absorption kinetics. Retention is substantially enhanced with a change in nutrient absorption condition at the luminal wall, with a nutrient-dependent absorption rate that saturates at high nutrient concentrations, increasing nutrient availability in the bulk and promoting bacterial growth. For instance, changing the absorption kinetics to be nutrient-dependent, relative to the nutrient-independent kinetics, bacterial load increases by nearly two orders of magnitude, corresponding to approximately $5 \%$ increase in nutrient availability.

Finally, the presence of crypts and villi promotes bacterial retention by increasing the diffusion-dominated region where bacterial growth can persist, and by altering the surface area for nutrient absorption. We quantify this by changing the ratio of crypt to villus width, $\chi$. Relative to a domain with a flat luminal surface $\chi=0$ (merged villi), we find that a value of $\chi=1$ leads to an increase in bacterial retention by one order of magnitude. Altering the value of $\chi$ affects bacterial retention by the competing mechanisms of modifying the diffusion-dominated space and by altering the available nutrients in the bulk, resulting in an intermediate value of $\chi \sim 10$, that maximizes bacterial retention by three orders of magnitude when compared to $\chi=0$. Retention drops down as $\chi$ is increased further, with values approaching $\chi=0$ in the limit of a villi-less domain. Interestingly, we find similar values of $\chi$ that have been reported experimentally~\cite{winne1989effect_villosity,moog1981lining,lim2015flow}.

There are several limitations in our study that are important to highlight. Our model implements a Womersley solution at the inlet to model the unsteady flow field, whereas a fully compliant and pulsatile wall could be physiologically more realistic. Our results, however, are consistent with past studies that have shown wall pulsatility to have a limited role, and the bulk flow induced by such pulsatility to primarily govern bacterial dynamics~\cite{codutti2022changing}. A key assumption in our model is that the villi are stationary. In reality, the dynamic motion of the villi may induce microscale mixing and has been the subject of prior studies~\cite{codutti2022changing,cremer2016effect,ishikawa2011transport}. Additionally, our model does not account for the presence of mucus in the crypts, which is expected to induce non-Newtonian effects~\cite{johansson2013gastrointestinal_mucus, ermund2013studies_mucoasal}. 

Our model represents bacteria as motile species, whereas a substantial fraction of bacteria in the small intestine reside as non-motile aggregates and biofilms. In order to model them, along with lower diffusivity, adhesion and non-Newtonian rheology need to be modeled~\cite{berg2004coli,donaldson2016gut}. To assess the sensitivity of our results to bacterial diffusivity, we also numerically varied $D_B$ over two orders of magnitude, keeping other parameters constant. We found that $\langle B \rangle (t_G)$ increases monotonically with decreasing $D_B$, since a lower value of diffusivity enhances bacterial retention in the diffusion-dominated niche formed by the crypts and villi. We therefore expect that bacterial aggregation and reduced diffusivity will further enhance bacterial retention in the diffusion-dominated niche of crypts and villi by protecting them from washout. This could be an interesting direction for future work. A future study could also extend our framework to implement multi-species reaction-advection-diffusion models, which would allow the study of selective growth and competition among bacterial species~\cite{jones2019steady_LVM, wong2023fluid}. 

A physical understanding of the fundamental mechanisms governing the bacterial dynamics will be useful on several levels. The identification of the key controlling factors will guide the development of novel therapeutic strategies against pathological conditions emerging from an imbalance in the nutrient-bacterial dynamics. Our results also suggest that it may be possible to control bacterial retention by careful modulation of flow, reaction conditions, absorption kinetics, and SI-lining morphology. Control in this sense could be achieved by the use of externally applied stimulation~\cite{furness2012enteric_stimu}, use of therapeutic drugs~\cite{birmingham2014bioelectronic_stimu, valdes2018role_drugs} that target reaction and absorption dynamics, and related strategies.

\section*{Acknowledgments}
We acknowledge many fruitful interactions with Paul Fischer and James Brasseur. The numerical simulations were conducted with generous support from the High Performance Computing Center at Iowa State University. SM acknowledges partial support from National Science Foundation (award number CBET--2447492). 

\section*{Data Availability Statement}
The simulation files that support the findings of this article are openly
available~\cite{zenodo_gutnek}.

%\bibliography{gut}

\providecommand{\noopsort}[1]{}\providecommand{\singleletter}[1]{#1}%

\end{document}